\documentclass[preprint,12pt,a4paper]{elsarticle}

\usepackage{xcolor}
\usepackage[normalem]{ulem}

\DeclareRobustCommand{\DEL}[1]{{\color{red}\sout{#1}}}

\usepackage{amsmath,amssymb,bm,graphicx}
\usepackage{tikz}
\usetikzlibrary{arrows.meta}
\usepackage{pgfplots}
\pgfplotsset{compat=1.18}
\tikzset{
  nX/.style={circle,draw=black!70,fill=white,minimum size=8pt,inner sep=0pt,line width=0.6pt},
  nY/.style={circle,draw=black!70,fill=black!80,minimum size=8pt,inner sep=0pt,line width=0.6pt},
  nZ/.style={circle,draw=black!70,fill=black!25,minimum size=8pt,inner sep=0pt,line width=0.6pt},
  tri/.style={fill=blue!12,draw=blue!45,line width=0.5pt,line join=round},
  edg/.style={draw=black!60,line width=0.9pt},
  go/.style={-{Stealth[length=5pt]},line width=0.7pt,black!70},
}
\usepackage{hyperref}
\newcommand{\dd}{\mathrm{d}}
\newcommand{\tr}{\operatorname{tr}}
\newcounter{res}
\newcommand{\Result}[1]{\refstepcounter{res}\par\medskip\noindent\textbf{Result~\theres}\ (\textit{#1}).\ }
\newcommand{\Proof}{\par\noindent\textit{Proof.}\ }
\newcommand{\eop}{\hfill$\square$\par\medskip}
\newcounter{obs}
\newcommand{\Observation}[1]{\refstepcounter{obs}\par\medskip\noindent\textbf{Numerical observation~\theobs}\ (\textit{#1}).\ }

\begin{document}

\begin{frontmatter}

\title{Multimolecular transmission kinetics on hypergraphs:\\
thresholds, effective exponents and dynamical consequences of higher-order incidence}

\author[uba]{Lucas Diaz Celauro\corref{cor1}}
\ead{l.diazcelauro@df.uba.ar}
\cortext[cor1]{Corresponding author.}
\affiliation[uba]{organization={Departamento de F\'isica, Facultad de Ciencias Exactas y Naturales, Universidad de Buenos Aires},
            city={Buenos Aires},
            country={Argentina}}

\author[uba]{Pablo Balenzuela}
\ead{balen@df.uba.ar}

\author[dcmp,gotham]{Jesús Gómez-Gardeñes}
\ead{gardenes@unizar.es}
\affiliation[dcmp]{organization={Department of Condensed Matter Physics, University of Zaragoza}, 
    city={50009 Zaragoza}, 
    country={Spain}}
\affiliation[gotham]{organization={GOTHAM lab, Institute for Biocomputation and Physics of Complex Systems (BIFI),
University of Zaragoza},
    city={50018 Zaragoza},
    country={Spain}}

\author[ib]{Marcelo Kuperman}
\ead{marcelo.kuperman@ib.edu.ar}
\affiliation[ib]{organization={Centro At\'omico Bariloche and Instituto Balseiro (CNEA), CONICET},
            city={Bariloche},
            country={Argentina}}

\date{\today}

\begin{abstract}
Mean-field models of contagion inherit a bilinear incidence from the law of mass action. We study multimolecular incidence, $\beta S^{p}I^{q}$, when its exponents originate in group interactions on hypergraphs. In the closed SIS model on a 3-uniform hypergraph, the triadic channel produces a saddle-node curve, bistability below the pairwise threshold and a finite critical seed, all in closed form. Fractional exponents are shown to be effective exponents of the number of active transmission motifs; on random hypergraphs they depart from their annealed value only when the infection is correlated with the hyperdegree structure, an effect amplified by a heavy tail, and an effective exponent below one would remove the epidemic threshold while the critical seed varies by orders of magnitude at fixed mean-field rates. With a second variable the same term produces oscillations: a trace identity shows that, in a broad class of compartmental models, they require the elasticity of the incidence to exceed one, and the Hopf locus of the higher-order SIRS model, obtained in closed form, exists only for a rate of immunity loss below $(\sqrt5-1)/2$ times the recovery rate. Simulations show that the mean-field oscillatory region is only partially realized on sparse random hypergraphs, and that a stable mean-field cycle can be unobservable in a finite population.
\end{abstract}





\end{frontmatter}

\section{Introduction}
\label{sec:intro}

The mathematical theory of epidemics has always been, to a large extent, applied chemical kinetics. In the SIR equations of Kermack and McKendrick \cite{KM27} the rate of new infections is proportional to the product of the susceptible and infectious densities, the law of mass action for the reaction $S+I\to 2I$. Wilson and Worcester \cite{WW45} proposed instead a transmission term $\beta S^{p}I^{q}$, and Liu, Levin and Iwasa \cite{LLI86} and Liu, Hethcote and Levin \cite{LHL87} showed that as soon as $p\neq1$ or $q\neq1$ the phase portrait changes qualitatively: multiple endemic states, saddle-node bifurcations and periodic orbits become possible. Fits of the order of the transmission kinetics to COVID-19 data return exponents well below one \cite{MG21}, and group interactions, formalized through hypergraphs and simplicial complexes \cite{Ia19,Bat20,Bat21}, generate nonlinear incidence from the microscopic level upwards. In this picture the exponents are a consequence of the structure of the interactions and not a free parameter of a fit.

We ask what such exponents do to the dynamics of contagion when they have a microscopic origin in group interactions. The baseline is a SIS model with pairwise edges and triads, whose mean field is known \cite{Ia19,Mat20,Arr20}: pairwise transmission decides whether an arbitrarily small seed grows, and triadic transmission produces a saddle-node bifurcation, bistability below the pairwise threshold and a finite critical seed. The first question concerns the exponent itself. An integer exponent counts the nodes taking part in an elementary event, while fits return fractional ones; we give a fractional exponent an operational meaning on a hypergraph, compute it exactly in two limits, measure it, and find that it departs from its annealed value only when the position of the infection is correlated with the structure of the substrate. An effective exponent below one, which the ordered limit allows for a heavy hyperdegree tail, would remove the epidemic threshold of the higher-order channel, and the critical seed that decides eradication varies by orders of magnitude at fixed mean-field rates. The second question concerns dynamics. A scalar mean field cannot oscillate, whatever the exponent. With a second variable, here an immune compartment (SIRS), the triadic term destabilizes the endemic state as the termolecular step of the Brusselator does \cite{PL68,Pri80}; a trace identity makes precise that, within a broad class of two-variable compartmental models, a Hopf bifurcation requires the elasticity of the incidence with respect to the infectious density to exceed one.

The higher-order SIRS model was analysed by Wang, Zhao, Luo and Leng \cite{Wan21}, who report its thresholds, the bistable region with hysteresis and its limit cycles. What we add to it is the saddle-node curve and the Hopf locus in closed form, an exact bound on the rate of immunity loss for oscillations, $\rho<(\sqrt5-1)/2$ in units of the recovery rate, the classification of the bifurcation, a criterion for when a mean-field cycle is observable in a finite population, and a direct measurement of the closure error of mean field. The trace identity organizes results that are known for power-law incidence \cite{LLI86,LHL87,HvdD91}. The analysis of effective exponents is, as far as we could establish, new.

Section~\ref{sec:multi} introduces multimolecular incidence and its hypergraph origin, Sec.~\ref{sec:sis} recalls the SIS baseline, and Sec.~\ref{sec:exponents} studies effective exponents and their consequences. Section~\ref{sec:sirs} adds a second variable: the Brusselator, the trace identity and the higher-order SIRS model, in mean field and in simulation. Section~\ref{sec:discussion} discusses the consequences for eradication, the relation to previous work and open problems, and Sec.~\ref{sec:conclusions} concludes. Derivations, methods and extended numerical results are in the Appendices.

\section{Multimolecular incidence and its hypergraph origin}
\label{sec:multi}

The bilinear incidence of the classical SIR model \cite{KM27,AM87,Bai75} corresponds to the elementary reaction $S+I\to2I$ and rests on spatial homogeneity, on a contact rate linear in the density and on a transmission probability per contact that does not depend on the local density. Wilson and Worcester \cite{WW45} replaced it by
\begin{equation}
\mathcal F(S,I)=\beta\, S^{p} I^{q},\qquad p,q>0,
\label{eq:powerlaw}
\end{equation}
whose qualitative consequences were worked out later \cite{LLI86,LHL87,HvdD91}; Hochberg \cite{Hoc91} and Hethcote \cite{Het94} survey nonlinear transmission, and nonlinear incidence also enters pattern-forming instabilities in spatial models \cite{Wan14,Jia23}. Sublinear exponents describe saturation or shielding, superlinear ones cooperative transmission. Mun and Geng \cite{MG21} fitted the daily active cases of 127 countries to $\dot I=kSI^{n}-k_rI$ and found the linear model consistently rejected in favour of $n\simeq0.33\pm0.08$; related evidence comes from generalized-growth descriptions of early outbreaks \cite{Vib16,Kom20}, and fractal kinetics offers a different route, with an exponent acting on time rather than on the densities \cite{KMa20}. Such fits are contaminated by testing and reporting and do not identify a mechanism, but they show that bilinear incidence is not the null hypothesis it is often taken to be.

\label{sec:hyperorigin}
On a hypergraph the exponents are not phenomenological. Let $\mathcal H$ have $N$ nodes and $M_\ell$ hyperedges of size $\ell$, and let a hyperedge transmit, at rate $\lambda_\ell$, only when it contains exactly $q$ infectious and $p=\ell-q$ susceptible nodes, one susceptible becoming infected per event. If the states of the nodes are uncorrelated with their position (the annealed, or homogeneous mean-field, closure) the expected number of active hyperedges is $M_\ell\binom{\ell}{q}\,i^{q}s^{p}$, with $i=I/N$, $s=S/N$, and
\begin{equation}
\dot i\Big|_{\rm inf}=\frac{\lambda_\ell M_\ell}{N}\binom{\ell}{q}\; s^{p}\, i^{q}\;\equiv\;\beta\, s^{p}i^{q},
\label{eq:hyperincidence}
\end{equation}
which is Eq.~\eqref{eq:powerlaw}. The simplest nontrivial case, $\ell=3$ and $q=2$, gives with $M_3=N\langle h\rangle/3$ ($\langle h\rangle$ the mean hyperdegree) the incidence $\beta_h\,s\,i^{2}$, $\beta_h=\lambda_h\langle h\rangle$. Exponents obtained in this way are integers: $q$ counts the infectious nodes that must be present simultaneously in a hyperedge. A noninteger exponent cannot mean a fractional number of agents in an event and must be an effective exponent that emerges after coarse-graining, which we make operational in Sec.~\ref{sec:exponents}. In the microscopic models below $p=1$, and the word multimolecular is an analogy with chemical kinetics, not an equivalence.

For $q<1$ the per-capita transmission rate $\beta S I^{q-1}$ diverges as $I\to0$, which seems at odds with shielding as the origin of sublinearity. The two are compatible because shielding is density dependent: an isolated infectious individual is surrounded by susceptibles and nearly all its contacts are productive, while in a dense cluster only the boundary transmits. The argument is heuristic, and what replaces it on a hypergraph is the subject of Sec.~\ref{sec:exponents}.

\section{The SIS baseline on a 3-uniform hypergraph}
\label{sec:sis}

We consider $N$ nodes carrying a pairwise graph and a 3-uniform hypergraph on the same node set, generated independently, with reactions
\begin{align}
S+I&\xrightarrow{\lambda_p}2I, \label{eq:rx1}\\
S+2I&\xrightarrow{\lambda_h}3I, \label{eq:rx2}\\
I&\xrightarrow{\mu}S. \label{eq:rx3}
\end{align}
The pairwise channel is active on an edge with one susceptible and one infectious node, the higher-order one on a triad with two infectious nodes and one susceptible, and the exact total rates are $R_p=\lambda_pM_{SI}$ and $R_h=\lambda_hM_{SII}$ in terms of the numbers of such edges and triads. With
\begin{equation}
\beta_p=\lambda_p\langle k\rangle,\qquad \beta_h=\lambda_h\langle h\rangle,\qquad r_p=\frac{\beta_p}{\mu},\qquad r_h=\frac{\beta_h}{\mu},\qquad \tau=\mu t,
\label{eq:betas}
\end{equation}
the homogeneous mean field is \cite{Ia19}
\begin{equation}
\frac{\dd i}{\dd\tau}=i\big[(1-i)(r_p+r_hi)-1\big]=i\big[-r_hi^{2}+(r_h-r_p)\,i+(r_p-1)\big],
\label{eq:SISnorm2}
\end{equation}
where $i^{2}(1-i)$ is the macroscopic signature of $S+2I\to3I$. Besides $i=0$, the equilibria are
\begin{equation}
i_{\pm}=\frac{r_h-r_p\pm\sqrt{\Delta}}{2r_h},\qquad \Delta=(r_p+r_h)^{2}-4r_h ,
\label{eq:roots}
\end{equation}
and $i=0$ is stable if and only if $r_p<1$: the higher-order rate does not enter the linear threshold, because its contribution is quadratic in $i$. Pairwise transmission decides the invasion from an infinitesimal seed; triadic transmission controls the amplification at finite prevalence. For $r_p>1$ only $i_+$ is physical and it attracts every $i(0)>0$. For $0\le r_p<1$ the two roots become positive, the upper one stable and the lower one unstable (\ref{app:sis}), above the saddle-node curve
\begin{equation}
r_h^{\rm SN}(r_p)=\big(1+\sqrt{1-r_p}\big)^{2},
\label{eq:rhSN}
\end{equation}
above which $i=0$ and $i_+$ coexist, separated by the critical seed
\begin{equation}
i_c=i_-=\frac{r_h-r_p-\sqrt{(r_p+r_h)^{2}-4r_h}}{2r_h}.
\label{eq:ic}
\end{equation}
For purely higher-order transmission the fold sits at $r_h=4$. The full phase structure is drawn in Fig.~\ref{fig:phase-regions} of \ref{app:sis}.

The simulations (Erd\H{o}s--R\'enyi pairwise layer and random 3-uniform hypergraph, $N=10^{4}$, \ref{app:methods}) reproduce this structure. At $(r_p,r_h)=(1.5,10)$ the pairwise-only model settles at a prevalence of $0.311\pm0.002$ (mean field $1/3$) and the mixed one at $0.9013\pm0.0002$ (mean field $i_+=0.905$), with $85\%$ of the infection events produced by the triadic channel once the outbreak is established (twenty realizations each). With $r_p=0$ and $r_h=10$ the same small seed, $i_0=0.01$, goes extinct in all twenty runs, below the critical seed $i_c=0.113$. Pairwise transmission nucleates, triadic transmission amplifies. Inside the bistable region, at $(0.4,12)$, Eq.~\eqref{eq:roots} gives $i_-=0.0548$ and $i_+=0.9118$. With two hundred realizations per seed, seeds up to $i_0=0.03$ always went extinct and seeds from $i_0=0.07$ on always converged to $i=0.907$. In between, the extinction probability falls from $0.990$ $[0.975,0.996]$ at $i_0=0.050$ to $0.010$ $[0.003,0.036]$ at $i_0=0.066$ ($95\%$ Wilson intervals), and crosses one half at $i_0\simeq0.058$, $6\%$ above the mean-field separatrix, a shift consistent with the measured closure factors (\ref{app:numerics}).

\label{sec:SISnoosc}
Since $s+i=1$, the SIS mean field is a scalar autonomous equation, and this remains true with hyperedges of any size, $\dot i=(1-i)\sum_{\ell}\beta_\ell\, i^{\ell-1}-\mu i$. The arity controls the number of equilibria, at most $\ell_{\max}-1$ positive ones, but not the type of attractors: a one-dimensional flow has no periodic orbits. In the SIS model the effect of the higher-order terms is entirely static, and whether they have dynamical consequences once a second variable is available is the subject of Sec.~\ref{sec:sirs}.

\section{Effective exponents and hypergraph topology}
\label{sec:exponents}

\subsection{Operational definition and the annealed limit}

A noninteger exponent cannot be a property of the elementary event, which involves a fixed number of nodes. It is a property of the counting of the elementary events available at a given prevalence, and this counting is the quantity that appears in the exact microscopic rate $R_h=\lambda_hM_{SII}$. Define the expected number of active triads at prevalence $i$ and the effective exponents through
\begin{equation}
A(i)=\mathbb E\big[M_{SII}\big]\sim i^{\,q_{\rm eff}}(1-i)^{\,p_{\rm eff}} .
\label{eq:Aeff}
\end{equation}
Homogeneous mean field corresponds to $A(i)=3M_3\,i^{2}(1-i)$, that is, $q_{\rm eff}=2$ and $p_{\rm eff}=1$. A fractional $q_{\rm eff}$ is a scaling exponent for the number of active transmission motifs; in the language of Sec.~\ref{sec:open}, it is the elasticity of the higher-order incidence with respect to the prevalence.

To evaluate Eq.~\eqref{eq:Aeff} one must specify how the infectious set is placed. We use the family
\begin{equation}
\pi_v=\min\{1,\;c\,h_v^{\,\omega}\},\qquad \frac1N\sum_v\pi_v=i,
\label{eq:placement}
\end{equation}
with $h_v$ the hyperdegree of node $v$ and $c$ fixed by the prevalence. For independent infections the expectation is exact: a hyperedge $\{a,b,c'\}$ is active with probability $\pi_a\pi_b(1-\pi_{c'})+\pi_a\pi_{c'}(1-\pi_b)+\pi_b\pi_{c'}(1-\pi_a)$. The limits are $\omega=0$, uniform placement (the annealed state), and $\omega\to\infty$, where the infectious set is the $iN$ nodes of largest hyperdegree (the ordered state).

\Result{Annealed exponent}\label{res:annealed}
In the annealed state $A(i)=3M_3\,i^{2}(1-i)$ exactly, for every 3-uniform hypergraph. Hence $q_{\rm eff}=2$ and $p_{\rm eff}=1$ regardless of topology.

\Proof Under independent uniform placement each triad is active with probability $3i^{2}(1-i)$ whatever its position, and the expectation is linear in the number of triads. \eop

The topology by itself, whether hyperedges are uniform, concentrated on hubs, aligned with triangles, inside communities or drawn from a heavy-tailed configuration model, cannot generate a fractional exponent. What generates it is the correlation between the infection state and the position in the hypergraph, which is what the dynamics builds.

\subsection{Group prevalence and the ordered limit}

The hyperdegree distribution $P(h)$ has a mean $\langle h\rangle=3M_3/N$ fixed by the density, but its shape is free: Poisson in a homogeneous hypergraph, $P(h)\sim h^{-\gamma}$ in a heavy-tailed one, where empirical group-participation data typically fall in $2<\gamma<3$. In a configuration-model picture every node $v$ carries $h_v$ stubs, one per group it joins, and a hyperedge is a random draw of three stubs (\ref{app:exponents}). The relevant prevalence is then the probability that a stub picked at random belongs to an infectious node,
\begin{equation}
\Theta(i)=\frac{\sum_vh_v\pi_v}{\sum_vh_v},
\label{eq:Theta}
\end{equation}
a hyperdegree-weighted prevalence, to be compared with $i=N^{-1}\sum_v\pi_v$. If the infection ignores the hyperdegree, $\Theta=i$ whatever $P(h)$, which is the annealed result restated; if it sits on nodes with many memberships, $\Theta>i$, and $\Theta/i$ measures how much the infection is over-represented inside groups. Treating the three slots of a triad as independent draws,
\begin{equation}
\frac{A(i)}{3M_3}\simeq\Theta^{2}(1-\Theta),
\label{eq:ATheta}
\end{equation}
the mean-field expression with $i$ replaced by $\Theta$: the effective exponent of $A$ is twice that of $\Theta$ while $1-\Theta$ is inert. $\Theta$ plays the role of the degree-weighted prevalence of heterogeneous mean-field theory.

In the ordered limit the infectious set is the set of nodes with $h\ge h_c(i)$, with $\int_{h_c}^{\infty}P(h)\,\dd h=i$. For $P(h)\sim h^{-\gamma}$, $\gamma>2$, this gives $h_c\propto i^{-1/(\gamma-1)}$ and $\Theta\propto h_c^{\,2-\gamma}\propto i^{(\gamma-2)/(\gamma-1)}$ (\ref{app:exponents}): as the epidemic is driven towards extinction, the fraction of group slots it occupies decays much more slowly than the fraction of individuals.

\Result{Ordered-limit exponent}\label{res:ordered}
For a 3-uniform configuration-model hypergraph with $P(h)\sim h^{-\gamma}$, $\gamma>2$, and infection ordered by hyperdegree, while $\Theta\ll1$,
\begin{equation}
A(i)\propto\Theta(i)^{2}\propto i^{\,2(\gamma-2)/(\gamma-1)},\qquad q_{\rm eff}=\frac{2(\gamma-2)}{\gamma-1}.
\label{eq:qeff}
\end{equation}
The exponent is fractional for almost every $\gamma$ ($4/3$ for $\gamma=4$, $2/3$ for $\gamma=2.5$) and crosses unity exactly at $\gamma=3$, the borderline that also separates pairwise networks with and without an epidemic threshold \cite{PCVV15}.

\begin{figure}[htbp]
\centering
\begin{tikzpicture}
\begin{axis}[
    width=0.66\textwidth,
    height=0.44\textwidth,
    xmode=log,ymode=log,
    xmin=1e-4,xmax=1,
    ymin=1e-4,ymax=1.5,
    xlabel={node prevalence $i$},
    ylabel={group prevalence $\Theta$},
    axis lines=left,
    samples=100,
    legend style={draw=none,at={(0.98,0.02)},anchor=south east,font=\small},
    clip=true
]
\addplot[black,thick,domain=1e-4:1] {x};
\addlegendentry{annealed: $\Theta=i$ (slope 1)}
\addplot[black,dashed,thick,domain=1e-4:1] {x^0.444};
\addlegendentry{ordered, $\gamma=2.8$: slope $0.444$}
\addplot[black,dotted,thick,domain=1e-4:1] {x^0.333};
\addlegendentry{ordered, $\gamma=2.5$: slope $0.333$}
\end{axis}
\end{tikzpicture}
\caption{Group prevalence against node prevalence. When the infection ignores the hyperdegree the
two coincide. When it sits on the nodes with most group memberships, $\Theta$ decays with the
fractional exponent $(\gamma-2)/(\gamma-1)$, so the amplification $\Theta/i$ grows without bound as
the epidemic is driven towards extinction. Since $A\propto\Theta^2$, the number of active triads
inherits twice that exponent.}
\label{fig:theta}
\end{figure}
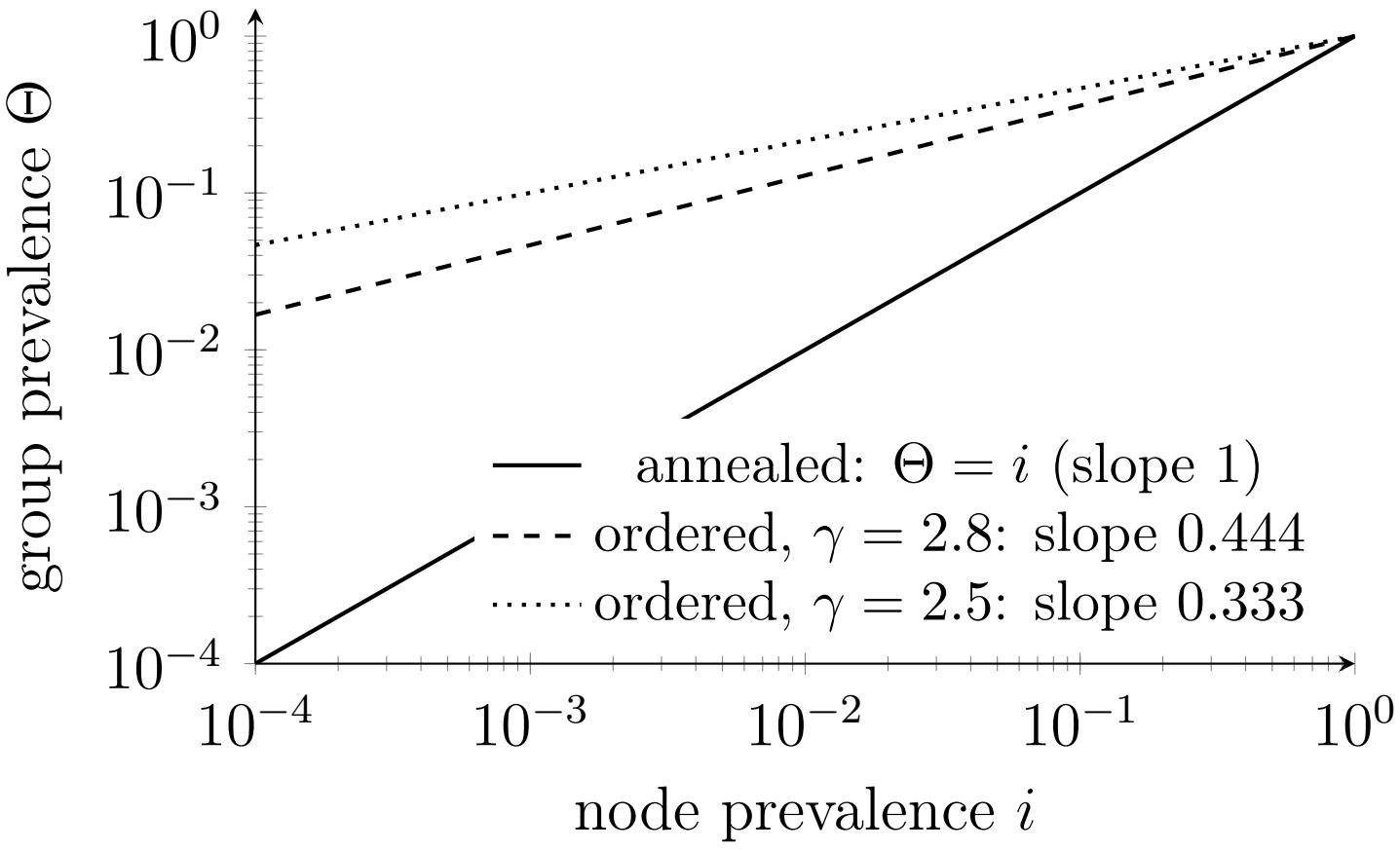

The effect is large: for $\gamma=2.8$ and $i=0.02$ the ordered state has $\Theta\simeq0.18$ against $0.02$, about $80$ times more active triads at the same number of infectious individuals. The epidemic is not larger, it is better placed (Fig.~\ref{fig:theta}).

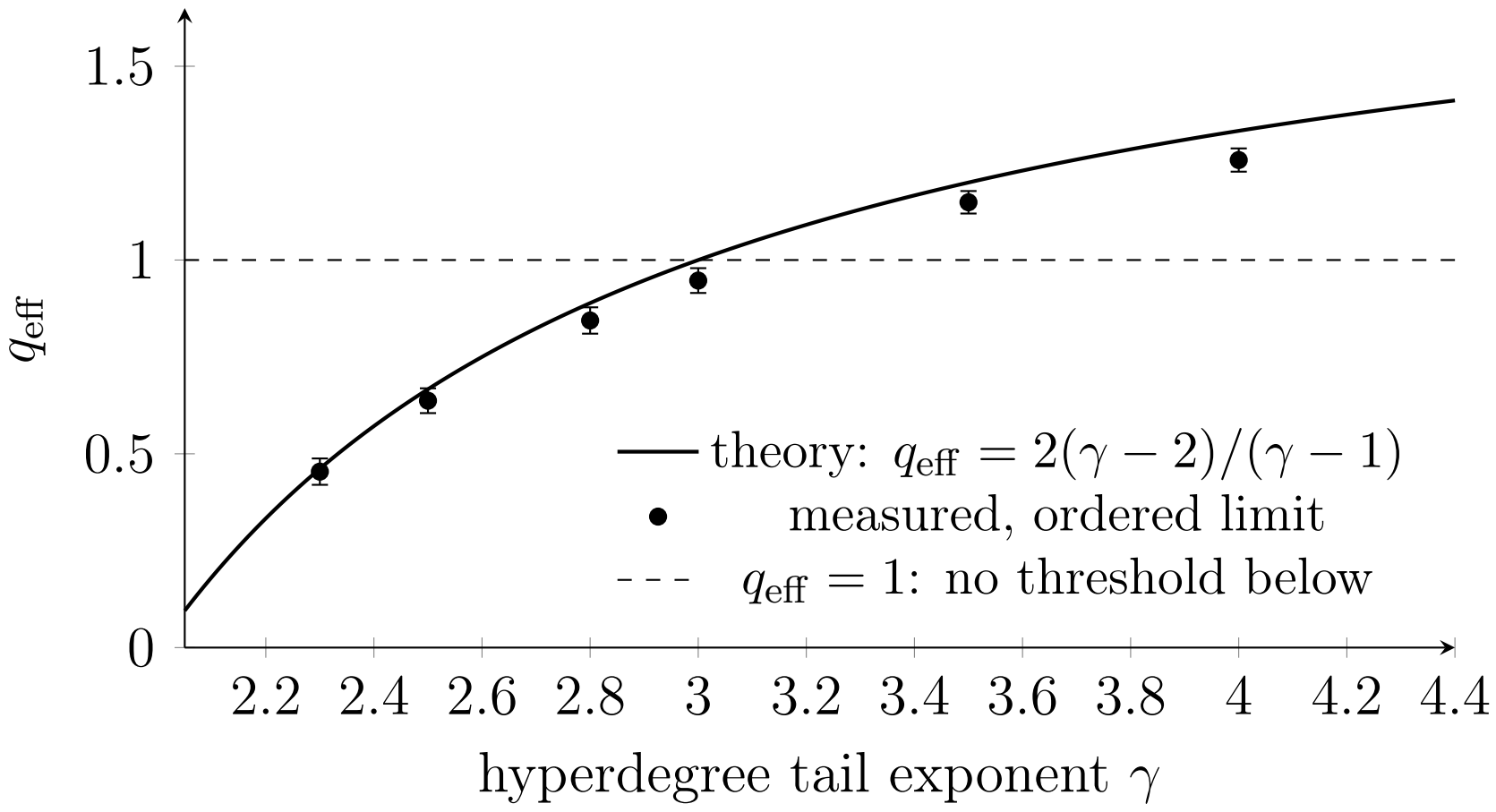
\begin{figure}[htbp]
\centering
\begin{tikzpicture}
\begin{axis}[
    width=0.80\textwidth,
    height=0.46\textwidth,
    xmin=2.05,xmax=4.4,
    ymin=0,ymax=1.65,
    xlabel={hyperdegree tail exponent $\gamma$},
    ylabel={$q_{\mathrm{eff}}$},
    axis lines=left,
    samples=200,
    legend style={draw=none,at={(0.98,0.04)},anchor=south east,font=\small},
    clip=false
]
\addplot[black,thick,domain=2.05:4.4] {2*(x-2)/(x-1)};
\addlegendentry{theory: $q_{\mathrm{eff}}=2(\gamma-2)/(\gamma-1)$}
\addplot[black,only marks,mark=*,mark size=1.7pt,
         error bars/.cd,y dir=both,y explicit]
    coordinates {
    (2.3,0.454) +- (0,0.034)
    (2.5,0.637) +- (0,0.032)
    (2.8,0.844) +- (0,0.034)
    (3.0,0.947) +- (0,0.032)
    (3.5,1.149) +- (0,0.029)
    (4.0,1.258) +- (0,0.030)};
\addlegendentry{measured, ordered limit}
\addplot[black,dashed,domain=2.05:4.4] {1};
\addlegendentry{$q_{\mathrm{eff}}=1$: no threshold below}
\end{axis}
\end{tikzpicture}
\caption{The ordered-limit exponent as a function of the hyperdegree tail. The prediction
\eqref{eq:qeff} is a parameter-free curve; the points are measured on configuration-model
hypergraphs at $N=2\times10^4$. The residual gap is attributed to finite size: the fitting window
does not reach $\Theta\ll1$. Below $\gamma=3$ the exponent falls under unity and the higher-order
epidemic threshold disappears (Sec.~\ref{sec:threshold}).}
\label{fig:qeff}
\end{figure}

The relation for $\Theta$ follows only from $P(h)$ and the ordering, whereas Eq.~\eqref{eq:qeff} also assumes independent slots and $\Theta\ll1$, a narrow window at finite $N$. Both exponents were therefore measured separately on configuration-model hypergraphs in the ordered limit ($N=2\times10^{4}$, $\langle h\rangle=20$). The exponent of $\Theta$ is reproduced within $0.07$ for $2.3\le\gamma\le4$, while that of $A$ comes out low by $0.01$ to $0.08$, which we attribute to finite size, since the fitting window does not reach $\Theta\ll1$ (Fig.~\ref{fig:qeff} and \ref{app:numerics}). The two exponents of Eq.~\eqref{eq:Aeff} must be fitted in separate windows, because a joint fit is ill-conditioned (\ref{app:exponents}); for $\gamma=2.8$ this gives $q_{\rm eff}=0.924$ and $p_{\rm eff}=1.020$, against a prediction of $0.889$ for $q_{\rm eff}$.

\subsection{What the dynamics selects}

Both limits are constructed states. At low prevalence the higher-order channel is nearly inactive, since it needs two infectious nodes in the same triad, so the pairwise layer decides where the infection sits, and the placement is biased towards high-hyperdegree nodes only if the hubs of the two layers coincide. We summarize this by the Pearson correlation across nodes, $\mathrm{corr}(k,h)$, a property of the substrate that is invisible to the mean-field rates, which only see $\langle k\rangle$ and $\langle h\rangle$. Four substrates with $\langle k\rangle=10$ and $\langle h\rangle=20$ separate heterogeneity from correlation: a homogeneous control and a heavy-tailed hypergraph ($\gamma=2.8$), both with $\mathrm{corr}(k,h)\simeq0$, and two hub-biased substrates, the second also heavy-tailed, with $\mathrm{corr}(k,h)\simeq0.97$ and $0.92$. The exponent is read on a quasi-stationary family, sweeping $r_p$ at $r_h=0$, so that $\Theta$ is a structural observable on the infectious set (a lower bound on the effect, checked at $r_h=0.2$; protocol in \ref{app:exponents}).

In the window $i\le0.35$ the control reproduces the annealed state, with a slope of $\Theta$ of $1.000$ and a shift of the exponent of $A$ of $-0.018$. The heavy-tailed substrate, despite $h_{\max}\simeq2.4\times10^{3}$ and $\sigma_h/\langle h\rangle\simeq2.0$, gives a slope of $0.999$, a shift of $-0.016$ and $\Theta/i\simeq1$: the epidemic spreads over the pairwise layer without noticing which nodes belong to many groups. Only on the two correlated substrates does the slope of $\Theta$ drop, to $0.732$ and $0.493$, towards the ordered-limit values computed on the same substrates ($0.50$ and $0.21$), with shifts of the exponent of $A$ of $-0.60$ and $-1.22$ and amplifications $\Theta/i$ of $2.7$ and $9.3$ at the low end of the window.

\Observation{Correlation is necessary, heterogeneity amplifies it}\label{res:correlation}
A broad hyperdegree distribution does not move the exponent by itself: when the infection spreads on a pairwise layer independent of the hyperdegree, the count of active triads is the mean-field one. The exponent moves only when the hypergraph is correlated with the channel that propagates the infection, and more so when the correlated substrate is also heavy-tailed, so that the Pearson coefficient alone does not determine it.

The first half of this statement is partly built into the construction, and the interplay between the two ingredients has been sampled at two points only (Sec.~\ref{sec:discussion}). It is also a design criterion for empirical applications: the rule that defines hyperedges from interaction data should be chosen so that the hubs of the two layers coincide.

\subsection{Consequences: the threshold and the critical seed}
\label{sec:threshold}

With effective exponents the prevalence obeys
\begin{equation}
\frac{\dd i}{\dd\tau}=r_p\,i(1-i)+r_h\,i^{\,q}(1-i)^{p}-i\equiv g_{q,p}(i),
\label{eq:phenom}
\end{equation}
with $g_{q,p}(i)\simeq r_hi^{q}+(r_p-1)i$ near $i=0$. For $q>1$ the threshold is $r_p=1$, as in Sec.~\ref{sec:sis}; for $q=1$ it moves to $r_p+r_h=1$; for $q<1$ the term $r_hi^{q}$ dominates, $g_{q,p}(i)>0$ for small $i$ and any $r_h>0$, and there is no threshold at all. The growth is then algebraic, $i(\tau)\simeq[(1-q)\,r_h\,\tau]^{1/(1-q)}$, and since the right-hand side is not Lipschitz at the origin, the time to reach a given prevalence from a seed $i_0$ stays bounded as $i_0\to0$, although $i\equiv0$ remains a solution.

\Result{Threshold destruction by a hyperdegree tail (conditional)}\label{res:threshold}
In the ordered limit $q_{\rm eff}<1$ if and only if $\gamma<3$. If the infection realizes the ordered limit, a hyperdegree tail with $\gamma<3$ destroys the epidemic threshold of the higher-order channel, as a degree tail with $\gamma<3$ destroys the threshold on pairwise networks, here disguised as a fractional exponent in the incidence.

On Eq.~\eqref{eq:phenom} at $r_p=0.5$, $r_h=10$ and $i_0=10^{-6}$ the trajectory goes extinct for $q=2$ and $1.4$ and invades, settling at $i\simeq0.90$, for $q=1$, $0.889$ and $0.667$. Three qualifications apply. The statement concerns the phenomenological equation and the ordered limit, and how strongly a real hypergraph realizes $q_{\rm eff}<1$ remains to be measured. The ordered placement is produced by the pairwise layer, so it presupposes an active pairwise channel: the result concerns the higher-order channel on top of it, not the overall threshold. And at finite $N$ the hyperdegree is cut off at $h_{\max}\sim N^{1/(\gamma-1)}$, so the absence of a threshold is a statement about $N\to\infty$, whose finite-size signature is an effective threshold that decreases with $N$.

A more immediate consequence is that the critical seed cannot be a universal fraction of the population. With $r_p=0$, Eq.~\eqref{eq:ic} gives the single mean-field value $i_c=[1-\sqrt{1-4/r_h}]/2$ for every topology and every placement of the seed. At $r_h=20$, $N=10^{4}$ and $\langle h\rangle=20$ this is $i_c=0.0528$ (528 nodes); the measured value, the crossing of the extinction probability through one half, is $1.3\times10^{-2}$ (126 nodes) for a random seed on a heavy-tailed hypergraph with $\gamma=2.8$, and at most two nodes sharing a hyperedge, a factor at least a factor $264$ below mean field, for a seed placed on hubs. On a homogeneous hypergraph mean field is accurate and the placement is nearly irrelevant ($651$ and $431$ nodes). At fixed density, six ensembles with identical $N$, $M_2$ and $M_3$, evaluated at $(r_p,r_h)=(0.4,12)$, where mean field predicts $i_c=0.0548$ for all, give critical seeds from $0.0553$ (uniform hyperedges) to $0.0085$ (heavy-tailed pairwise layer), while the endemic prevalence is reproduced in all six ($0.87$--$0.91$ against $0.9118$) (\ref{app:numerics}). Mean field gets the endemic state right and the basin boundary wrong, and the basin boundary is what matters for eradication.

\section{A second variable: the trace identity and the higher-order SIRS model}
\label{sec:sirs}

\subsection{The Brusselator and the trace identity}
\label{sec:brus}
\label{sec:open}

In chemical kinetics the termolecular step is best known for a consequence that needs two variables. The Brusselator \cite{PL68,Pri80,Pri97} consists of the steps $A\to X$, $2X+Y\to3X$, $B+X\to Y+D$ and $X\to E$, with $A$ and $B$ held constant by reservoirs; after rescaling,
\begin{equation}
\dot x = A + x^{2}y-(B+1)x,\qquad
\dot y = B x - x^{2}y .
\label{eq:bruss}
\end{equation}
The only stationary state is $(A,B/A)$, where $\tr J=B-1-A^{2}$ and $\det J=A^{2}>0$, so that a Hopf bifurcation occurs at $B_c=1+A^{2}$. Two features matter here. All the destabilizing power sits in $J_{11}=2xy-(B+1)=B-1$, a self-activation of $X$ produced by the autocatalytic step. And the system is open: $A\to X$ and $X\to E$ keep $x$ and $y$ independent. Closing it, with only $2X+Y\to3X$ and a conversion $X\to Y$, gives the scalar equation $\dot x=x^{2}(c-x)-kx$, which is Eq.~\eqref{eq:SISnorm2} with $r_p=0$ under the identification
\begin{equation}
X\leftrightarrow I,\qquad Y\leftrightarrow S,\qquad x^{2}y\leftrightarrow i^{2}s,
\label{eq:mapping}
\end{equation}
which turns $2X+Y\to3X$ into $S+2I\to3I$.

The role of the self-activation holds in a broad class of compartmental models. Consider
\begin{align}
\dot s&=-F(s,i)+\Phi(s,i), \label{eq:gen_s}\\
\dot i&=F(s,i)-\Gamma(s)\, i, \label{eq:gen_i}
\end{align}
with a per-capita removal rate $\Gamma>0$ that may depend on $s$ but not on $i$, an incidence $F\ge0$ non-decreasing in $s$ and a replenishment $\Phi$ non-increasing in $s$, and define the elasticity of the incidence with respect to the infectious density at an endemic equilibrium,
\begin{equation}
\varepsilon_I\equiv\frac{i\,\partial_iF}{F}\bigg|_{(s^{*},i^{*})}.
\label{eq:elasticity}
\end{equation}

\Result{Trace identity}\label{res:trace}
At an endemic equilibrium of Eqs.~\eqref{eq:gen_s}--\eqref{eq:gen_i},
\begin{equation}
\tr J=\Gamma(\varepsilon_I-1)-\big(\partial_sF-\partial_s\Phi\big),
\label{eq:traceidentity}
\end{equation}
with $J_{22}=\Gamma(\varepsilon_I-1)$ and $J_{11}=-\partial_sF+\partial_s\Phi\le0$, where $\Gamma=\Gamma(s^{*})$. Consequently, $\tr J>0$ requires $\varepsilon_I>1$.

\Proof At equilibrium $F=\Gamma i^{*}$, so $\partial_iF=\varepsilon_IF/i=\varepsilon_I\Gamma$ and, since $\Gamma$ does not depend on $i$, $J_{22}=\partial_iF-\Gamma=\Gamma(\varepsilon_I-1)$; $J_{11}$ follows by differentiation, and its sign from the monotonicity assumptions. \eop

The removal rate need not be constant. A dependence on $s$, as when removal is induced by contacts with non-susceptible individuals, whose density is $1-s$, changes only $J_{21}=\partial_sF-i\,\Gamma'(s)$, and therefore the determinant but not the trace. A dependence on $i$, in contrast, would add $-i\,\partial_i\Gamma$ to $J_{22}$.

A bilinear incidence, $\varepsilon_I=1$, makes $J_{22}$ vanish exactly, and a sublinear one makes it negative: neither can produce a Hopf bifurcation in this class, whatever the other parameters. The infectious compartment is the activator, and the activation must beat the removal. For power-law incidence the identity reproduces the known conditions \cite{LLI86,HvdD91}; for the open SIR model with demographic turnover it gives the necessary condition $q>1+d/\mu$ (\ref{app:open}). With delays or seasonal forcing bilinear incidence can oscillate, so the statement holds within the class defined above. Oscillations are thus a consequence neither of the second dimension alone, since the bilinear two-variable model is stable, nor of the nonlinearity alone, since a scalar equation cannot oscillate.

\subsection{The higher-order SIRS model: equilibria and saddle-node}

The minimal enlargement of the SIS model opens the recovery channel, $I\xrightarrow{\mu}R\xrightarrow{\nu}S$, keeping both transmission channels. With $\tau=\mu t$ and $\rho=\nu/\mu$,
\begin{align}
\frac{\dd s}{\dd\tau}&=-r_p\,s\,i-r_h\,s\,i^{2}+\rho\,(1-s-i), \label{eq:SIRSs}\\
\frac{\dd i}{\dd\tau}&=r_p\,s\,i+r_h\,s\,i^{2}-i, \label{eq:SIRSi}
\end{align}
a model of the type~\eqref{eq:gen_s}--\eqref{eq:gen_i} with $\Gamma=1$. The disease-free state has eigenvalues $r_p-1$ and $-\rho$, so the threshold is still $r_p=1$. At an endemic equilibrium $s(r_p+r_hi)=1$ and $\rho(1-s-i)=i$, that is,
\begin{equation}
s=1-c\,i,\qquad -r_h c\,i^{2}+(r_h-r_pc)\,i+(r_p-1)=0,\qquad c=1+\frac1\rho ,
\label{eq:SIRSquad}
\end{equation}
which for $c=1$, $\rho\to\infty$, reduces to the SIS problem. The discriminant vanishes on the saddle-node curve (\ref{app:sirs})
\begin{equation}
r_h^{\rm SN}(r_p)=\Big(1+\frac1\rho\Big)\big(1+\sqrt{1-r_p}\big)^{2},\qquad 0\le r_p<1,
\label{eq:SIRSSN}
\end{equation}
the SIS curve~\eqref{eq:rhSN} multiplied by $c$. From $s\ge0$ follows the prevalence ceiling $i^{*}\le\rho/(1+\rho)$, which has no SIS analogue ($0.107$ at $\rho=0.12$). At an endemic equilibrium (\ref{app:sirs})
\begin{align}
\tr J&=r_h\,s\,i-\rho-\frac is, \label{eq:SIRStr}\\
\det J&=i\Big[\frac{1+\rho}{s}-\rho\, r_h\, s\Big]. \label{eq:SIRSdet}
\end{align}

\Result{The autocatalytic reaction is the destabilizing ingredient}\label{res:autocat}
The only positive term of Eq.~\eqref{eq:SIRStr} carries $r_h$. With $r_h=0$ the endemic equilibrium is unconditionally stable, and $\tr J=0$ requires $r_hs^{2}>1$, hence $r_h>1$.

This is Eq.~\eqref{eq:traceidentity}: with $F=s(r_pi+r_hi^{2})$ and $r_p+r_hi=1/s$, $\varepsilon_I-1=r_hsi$. The Brusselator analogy holds at the level of the dynamics, provided the system is opened with $I\to R\to S$.

\subsection{The Hopf locus and its criticality}

Expression~\eqref{eq:SIRStr} parametrizes the Hopf surface exactly. Each state $(s,i)$ with $s+i<1$ determines a unique candidate point,
\begin{equation}
\rho=\frac{i}{1-s-i},\qquad r_h=\frac{\rho}{si}+\frac1{s^{2}},\qquad r_p=\frac1s-r_hi,
\label{eq:SIRSHopf}
\end{equation}
subject to $r_p\ge0$ and $\det J>0$: the first relation is $\rho(1-s-i)=i$, the second $\tr J=0$, the third the equilibrium condition. At fixed $\rho$, $i=\rho(1-s)/(1+\rho)$ and the locus depends on $s$ alone,
\begin{align}
r_h^{H}(s)&=\frac{1+\rho}{s(1-s)}+\frac1{s^{2}}, \label{eq:rhH}\\
r_p^{H}(s)&=\frac{(1+\rho-\rho^{2})\,s-\rho}{(1+\rho)\,s^{2}}, \label{eq:rpH}
\end{align}
with
\begin{equation}
\det J\big|_H=\frac is-\rho^{2},\qquad \omega_H=\sqrt{\frac is-\rho^{2}},
\label{eq:detH}
\end{equation}
the frequency at onset. No numerical continuation is needed to locate the bifurcation, only to classify it. The admissibility conditions restrict $s$ to $s_0\le s<s_{\rm BT}$, with $s_0=\rho/(1+\rho-\rho^{2})$, where $r_p^H=0$, and $s_{\rm BT}=1/(1+\rho+\rho^{2})$, a Bogdanov--Takens point where trace and determinant vanish together and the locus meets the saddle-node curve~\eqref{eq:SIRSSN}.

\Result{Exact bound on the immunity-loss rate}\label{res:golden}
The Hopf locus of the higher-order SIRS model is non-empty if and only if
\begin{equation}
\rho^{2}+\rho-1<0\quad\Longleftrightarrow\quad\rho<\frac{\sqrt5-1}{2}=0.618034\ldots
\label{eq:golden}
\end{equation}

\Proof $s_0<s_{\rm BT}$ reduces to $(\rho+1)(\rho^{2}+\rho-1)<0$ (\ref{app:sirs}). \eop

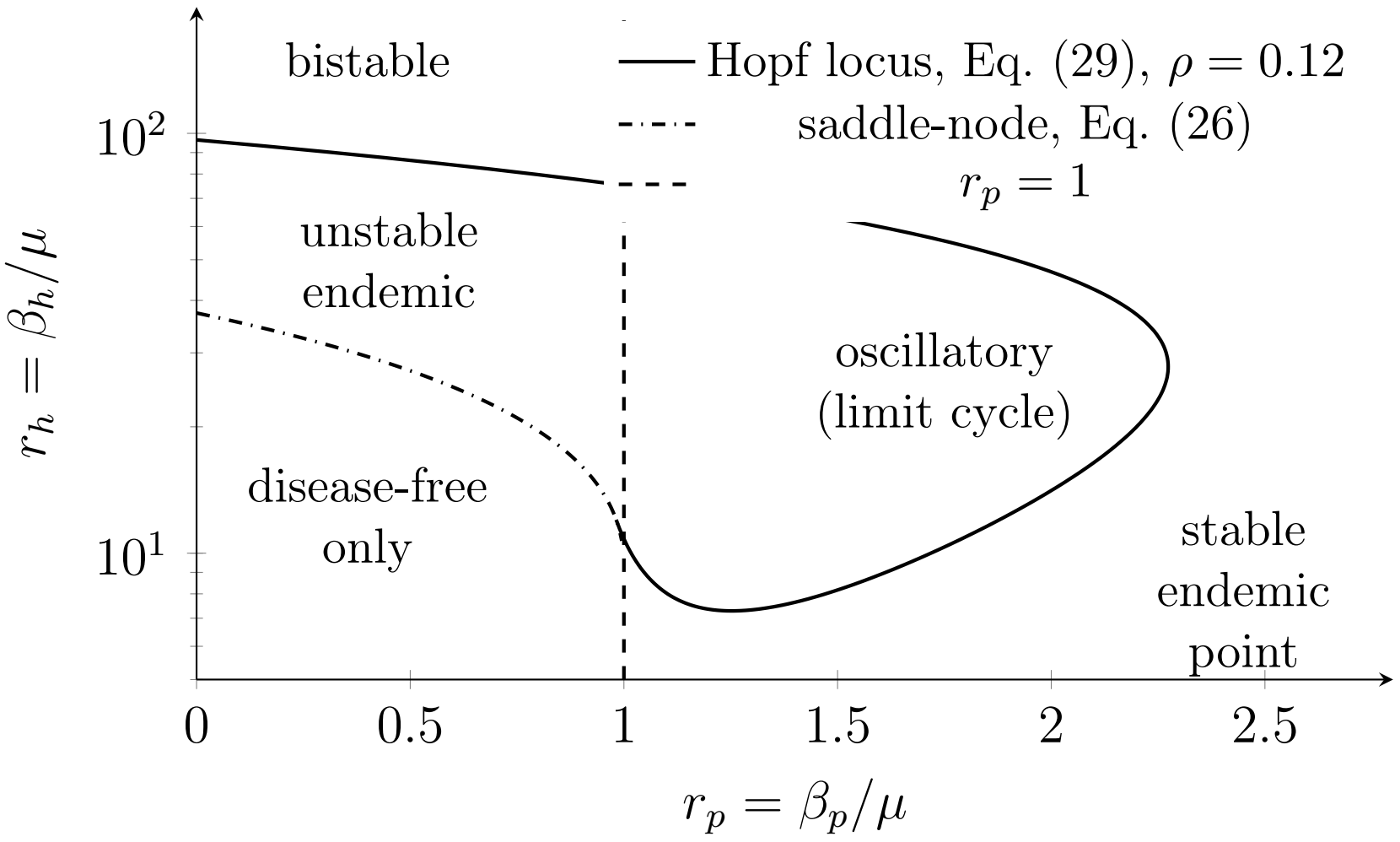
\begin{figure}[htbp]
\centering
\begin{tikzpicture}[
  declare function={
    sfun(\t)=1-\t*(1+1/0.12);
    rhf(\t)=0.12/(sfun(\t)*\t)+1/(sfun(\t))^2;
    rpf(\t)=1/sfun(\t)-rhf(\t)*\t;
  }
]
\begin{axis}[
    width=0.80\textwidth,
    height=0.50\textwidth,
    xmin=0,xmax=2.8,
    ymin=5,ymax=200,
    ymode=log,
    xlabel={$r_p=\beta_p/\mu$},
    ylabel={$r_h=\beta_h/\mu$},
    axis lines=left,
    legend style={draw=none,at={(0.98,0.98)},anchor=north east,font=\small},
    clip=true
]
\addplot[black,thick,domain=0.012694:0.095513,samples=400,variable=\t]
    ({rpf(\t)},{rhf(\t)});
\addlegendentry{Hopf locus, Eq.~\eqref{eq:SIRSHopf}, $\rho=0.12$}
\addplot[black,dash dot,thick,domain=0:0.995,samples=200] {(1+1/0.12)*(1+sqrt(1-x))^2};
\addlegendentry{saddle-node, Eq.~\eqref{eq:SIRSSN}}
\addplot[black,dashed,thick] coordinates {(1,5) (1,200)};
\addlegendentry{$r_p=1$}
\node[align=center,font=\small] at (axis cs:1.75,25) {oscillatory\\(limit cycle)};
\node[align=center,font=\small] at (axis cs:2.45,8) {stable\\endemic\\point};
\node[align=center,font=\small] at (axis cs:0.4,150) {bistable};
\node[align=center,font=\small] at (axis cs:0.45,50) {unstable\\endemic};
\node[align=center,font=\small] at (axis cs:0.4,12) {disease-free\\only};
\end{axis}
\end{tikzpicture}
\caption{Mean-field regimes of the higher-order SIRS model at $\rho=0.12$, drawn from the
closed-form Hopf locus \eqref{eq:SIRSHopf} and saddle-node curve \eqref{eq:SIRSSN}. Inside the locus
the endemic equilibrium is unstable: for $r_p>1$ the attractor is a limit cycle; for $r_p<1$ the
disease-free state is also stable, a stable cycle coexists with it only in a band below the upper
branch, and below that band every orbit goes to the disease-free state. Outside the locus the
endemic equilibrium is stable, and for $r_p<1$ it coexists with the disease-free state. Below the
saddle-node curve there is no endemic equilibrium.}
\label{fig:hopf}
\end{figure}

Immunity can be lost at most about $62\%$ as fast as recovery for the infection to oscillate; faster recharge of susceptibles prevents the delayed negative feedback that a cycle needs. The maximum of $r_p$ along the locus, attained at $s=2s_0$, is $r_p^{\max}=(1+\rho-\rho^{2})^{2}/[4\rho(1+\rho)]$, and the oscillatory region reaches $r_p>1$, where it does not compete with a stable disease-free state, only for $\rho<\rho^{\star}=\tfrac12\big[1+2\sqrt2-\sqrt{5+4\sqrt2}\,\big]\simeq0.282$ (\ref{app:sirs}). At $\rho=0.12$ the locus runs from $(r_p,r_h)=(0,96.5)$ to $r_p^{\max}=2.27$ and back to the Bogdanov--Takens point $(0.98,12.0)$, with a minimum $r_h=7.3$ and a linear period that is $6.8\,\mu^{-1}$ at its minimum and diverges at the Bogdanov--Takens end (Fig.~\ref{fig:hopf}).

A subcritical Hopf bifurcation would produce no observable oscillation. The first Lyapunov coefficient $\ell_1$, computed along the locus with the normal-form formula of Kuznetsov \cite{Kuz04}, is negative everywhere for $\rho\lesssim0.303$; at $\rho\simeq0.303$ a Bautin point appears, beyond which part of the locus is subcritical, and for $\rho\ge0.40$ the whole locus is. The subcritical branch is a second route to hysteresis. Along the cut $r_p=2$ at $\rho=0.12$ the cycle amplitude grows as the square root of the distance to each of the two Hopf points, measured in $r_h$, as expected for a supercritical bifurcation (\ref{app:numerics}).

How the cycles end depends on the side of $r_p=1$. For $r_p>1$ the tongue is bounded by two branches of the Hopf locus, and along a cut at fixed $r_p$ the cycle is born with zero amplitude on one branch and shrinks back to zero on the other: at $r_p=2$ the two Hopf points are $r_h=14.10$ and $r_h=46.79$. For $r_p<1$ the cycle born on the upper branch disappears, a short distance below it, in a global bifurcation, and further below the orbit leaving the unstable focus ends in the disease-free state. Crossing the Hopf locus by increasing $r_h$ does not raise the prevalence, as it would in the SIS model; it destroys the fixed point, and the time average of the cycle stays close to the unstable equilibrium, so that replacing the dynamics by its fixed point loses the oscillation but not the mean.

\subsection{Finite populations and the failure of the closure}

The cycles are relaxation oscillations, with valleys down to $i_{\min}\sim10^{-4}$. Since $i=0$ is absorbing, a cycle survives demographic noise only if the valley holds enough infectious individuals, and since the system spends in it a time of the order of the period, a few tens are needed. At the reference point $(r_p,r_h)=(2,30)$, $\rho=0.12$, on the sparse substrate ($\langle k\rangle=10$, $\langle h\rangle=20$), all eight runs go extinct at $N=10^{3}$ and $2.5\times10^{3}$, five of eight at $N=5\times10^{3}$, and none for $N\ge10^{4}$. The simulated valley holds about $4$ infectious individuals at $N=5\times10^{3}$ and $22$ at $N=10^{4}$ (\ref{app:numerics}).

\Observation{Observability of mean-field cycles}\label{res:observ}
Inside the mean-field oscillatory region, oscillations are observed only where the valley of the simulated cycle satisfies $Ni_{\min}\gg1$, a considerably smaller region. A stable mean-field limit cycle can be unobservable in a finite population.

\begin{figure}[htbp]
\centering
\includegraphics[width=\textwidth]{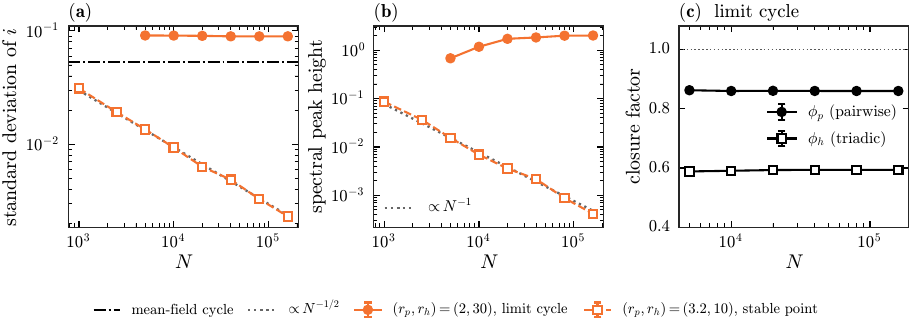}
\caption{Finite-size scaling of the higher-order SIRS model on the sparse substrate
($\langle k\rangle=10$, $\langle h\rangle=20$), $\rho=0.12$. Means over eight realizations, each with
a new substrate and a new dynamical seed; error bars are standard errors in (a) and (b), mostly smaller
than the markers, and standard deviations in (c). Filled symbols: $(r_p,r_h)=(2,30)$, inside the
oscillatory region; open symbols: $(3.2,10)$, a mean-field stable point. (a)~Standard deviation of
$i$: it saturates at $(2,30)$, above the mean-field cycle (dash-dotted), and decays as $N^{-1/2}$
(dotted) at $(3.2,10)$. (b)~Height of the spectral peak, which saturates for the limit cycle and decays
as $N^{-1}$ for the quasi-cycle. (c)~Closure factors along the limit cycle, Eq.~\eqref{eq:closure}:
they do not depend on $N$. At $(2,30)$ the points with $N<5\times10^{3}$ are missing because every run
went extinct.}
\label{fig:Nscaling}
\end{figure}

The converse error is also available: in the stable-focus region demographic noise produces quasi-cycles \cite{McK05,Alo07,Gho10}, and an autocorrelation-based oscillation index is appreciable even at $r_p>2.3$, where no Hopf bifurcation exists. The standard discriminant is the scaling with $N$: a genuine cycle has a finite amplitude as $N\to\infty$, a quasi-cycle decays as $N^{-1/2}$. We measured the standard deviation of $i$ for $N$ from $10^{3}$ to $1.6\times10^{5}$, with eight realizations per size (Fig.~\ref{fig:Nscaling}). Fitting $\mathrm{std}(i)\propto N^{-\alpha}$, the reference point gives $\alpha=0.006\pm0.001$, with a limit $\mathrm{std}(i)=0.0894\pm0.0004$, and a spectral peak that saturates: it is a limit cycle. At $(3.2,10)$, a mean-field stable point, $\alpha=0.509\pm0.005$ and the spectral peak decays as $N^{-1.05\pm0.04}$: it is a noise-driven quasi-cycle.

The stochastic cycle has a larger amplitude and a longer period than the mean-field one (standard deviation $0.089$ against $0.053$, period $16.4$ against $11.3$ at $N=1.6\times10^{5}$), and the discrepancy does not vanish as $N$ grows: it is a closure error, and it can be measured. Mean field assumes $M_{SI}\simeq2M_2si$ and $M_{SII}\simeq3M_3si^{2}$; the closure factors
\begin{equation}
\phi_p=\frac{M_{SI}}{2M_2\,s\,i},\qquad \phi_h=\frac{M_{SII}}{3M_3\,s\,i^{2}}
\label{eq:closure}
\end{equation}
are recorded along the run. In the SIS stationary state at $(r_p,r_h)=(1.5,10)$, as a control ($N=10^{4}$, $\langle k\rangle=10$, $\langle h\rangle=20$, twenty realizations), they are $\phi_p=0.986$ and $\phi_h=0.960$. During the SIRS oscillation at $(2,30)$ they are $\phi_p=0.8603\pm0.0006$ and $\phi_h=0.593\pm0.002$ (32 runs with $N\ge2\times10^{4}$), $40\%$ fewer active triads than mean field predicts, and they do not change with $N$ between $5\times10^{3}$ and $1.6\times10^{5}$ (Fig.~\ref{fig:Nscaling}c). The epidemic pulse burns out neighbourhoods: if two members of a triad are infectious, the third is likely already infectious or recovered, and a triad with two $I$ and one $R$ does not transmit. This is the closure problem of Sec.~\ref{sec:exponents} with the opposite sign.

Substituting $r_p\to\phi_pr_p$ and $r_h\to\phi_hr_h$, with the measured numbers and no refitting, the error of mean field at $(2,30)$, $N=1.6\times10^{5}$, drops from $31\%$ to $0.6\%$ for the period, from $28\%$ to $2.8\%$ for the mean prevalence, from $40\%$ to $19\%$ for the standard deviation of $i$ and from $57\%$ to $34\%$ for the peak-to-peak amplitude, the residual being due to the variation of $\phi_h$ along the cycle. The test is also qualitative. At $(r_p,r_h)=(0.5,110)$, $\rho=0.12$, inside the bistable region, naive mean field predicts the endemic state ($i\simeq0.098$) for every seed down to $i_0=0.005$; the simulation goes extinct for every seed up to $i_0=0.5$, and so does mean field with the measured $\phi$. The corrected endemic state still exists ($i\simeq0.090$), but from an entirely susceptible population the trajectory overshoots, accumulates recovered individuals and falls to the disease-free state: the closure error changes the fate of the system. The correction is a diagnostic, not a predictive closure. The closure error also displaces the oscillatory region: at $(2.2,47.9)$, $\rho=0.12$, where mean field has a stable endemic point, the simulation shows a limit cycle, with a standard deviation that does not decay with $N$, and mean field with the factors measured there has an unstable focus. How this depends on the immunity duration is discussed in \ref{app:numerics}.

\section{Discussion}
\label{sec:discussion}
\label{sec:herd}
\label{sec:lit}
\label{sec:open_problems}

\paragraph*{Consequences for eradication.}
The herd-immunity threshold $v_c=1-1/R_0$ assumes that pushing the reproduction number below unity leads to extinction. With multimolecular incidence this fails in four ways. If the effective exponent is below one there is no threshold to push below (Result~\ref{res:threshold}). In the bistable region the disease-free state coexists with a highly prevalent endemic state even for $r_p<1$, so that intervention must also bring the infection below the critical seed. The critical seed is not a population fraction: at fixed mean-field rates it varies by more than two orders of magnitude with the placement of the infection. And in the oscillatory regime the infection pulses through deep valleys, where naive mean field can predict persistence while the correlated dynamics predicts extinction. Thresholds computed from mean-field equations have to be corrected for the exponents that topology and dynamics select and for the correlations that the epidemic generates.

\paragraph*{Relation to previous work.}
Simplicial and hypergraph contagion \cite{Ia19,Lan20,Arr20,Mat20,StO21,Arr23,KG24} establishes that reinforced transmission produces discontinuous transitions, bistability and hysteresis, recently attributed to hyperedge overlap \cite{Mal25}; reviews are in Refs.~\cite{Bat20,Bat21,Bic23,Arr24}, and adaptive behaviour can neutralize the explosive transition \cite{Man26}. Landry and Restrepo \cite{Lan20} showed that heterogeneity and the correlation between link and triangle connections shift the onset of explosive transitions; the universal infection kernel from heterogeneous exposure \cite{StO21} and the heterogeneity of susceptibility that dictates the apparent order of compartmental models \cite{Ros20} are the closest relatives of Sec.~\ref{sec:exponents}. As far as we could establish, the ordered-limit exponent and the statement that the active-motif count departs from its annealed value only through the correlation between infection and hyperdegree, amplified by a heavy tail, are not in that literature. For SIRS, Wang \emph{et al.}\ \cite{Wan21} studied the model of Eqs.~\eqref{eq:SIRSs}--\eqref{eq:SIRSi} (their $v_\triangle$ plays the role of $r_h/r_p$); periodic solutions with generalized nonlinear incidence were known \cite{Ale04}, and Leng \emph{et al.}\ \cite{Len22} found a periodic outbreak coexisting with the disease-free state in a simplicial SIS model with demography, the closest precedent for the open-system route. Pair and motif-level closures \cite{Gle13,Bur21,Bur24} are the natural replacement for the measured closure factors.

\paragraph*{Open problems.}
The Bautin point of the SIRS model should be obtained analytically, like the bound of Result~\ref{res:golden}, and the global bifurcation that ends the cycles at $r_p<1$ identified. The disappearance of the threshold for $\gamma<3$ should be tested directly, by locating the effective threshold of the full model as a function of $N$; the exponent measurements should be extended to larger $N$ and to a continuous sweep of $\mathrm{corr}(k,h)$, and the elasticity at the endemic state measured separately from the low-prevalence exponent. The closure by $\Theta$ should be compared with a hyperdegree-resolved theory, and the measured closure factors replaced by a predictive pair or triadic approximation, with a state-dependent $\phi_h(s,i)$ for the cycle amplitude. An SEIRS version would test the trace identity with a third degree of freedom, and an empirical test could use a comment network with triadic hyperedges defined by a reproducible temporal rule chosen, following Numerical observation~\ref{res:correlation}, so that the hubs of the two layers coincide.

\section{Conclusions}
\label{sec:conclusions}

Nonlinear exponents in the incidence that come from group interactions act on contagion in two ways. Statically, in the SIS model on a 3-uniform hypergraph, the triadic channel leaves the pairwise threshold untouched but creates a saddle-node curve, bistability and a finite critical seed. The exponent itself has a microscopic meaning, as the scaling exponent of the number of active transmission motifs, and on a hypergraph it departs from its annealed value only when the position of the infection is correlated with the structure of the substrate, an effect that a heavy hyperdegree tail amplifies but cannot produce alone. An effective exponent below one, which a tail with $\gamma<3$ allows in the ordered limit, would remove the threshold of the higher-order channel, and the critical seed varies by orders of magnitude at fixed mean-field rates.

Dynamically, a second variable lets the same term destabilize the endemic state: within the class of two-variable compartmental models with a per-capita removal rate that does not depend on the infectious density, a Hopf bifurcation needs an elasticity of the incidence above one. In the higher-order SIRS model the saddle-node curve and the Hopf locus are available in closed form, and oscillations exist only for a rate of immunity loss below $(\sqrt5-1)/2$ times the recovery rate. On sparse random hypergraphs the closure removes about $40\%$ of the active triads during a pulse, the mean-field cycles are only partly realized, and a stable mean-field cycle can be unobservable in a finite population. The mean field fails in a structured way, and the closure factors, measurable without fitting, diagnose both the excess of active triads when the infection sits on hubs and their deficit during an epidemic pulse.

\section*{CRediT authorship contribution statement}
\textbf{Lucas Diaz Celauro:} Conceptualization, Methodology, Software, Formal analysis, Investigation, Visualization, Writing -- original draft, Writing -- review \& editing.
\textbf{Pablo Balenzuela:} Conceptualization, Formal analysis, Investigation, Visualization, Writing -- review \& editing, Supervision
\textbf{Jesús Gómez-Gardeñes:} Formal analysis, Visualization, Writing -- review \& editing
\textbf{Marcelo Kuperman:} Conceptualization, Formal analysis, Investigation, Visualization, Writing -- original draft, Writing -- review \& editing, Supervision

\section*{Declaration of competing interest}
The authors declare that they have no known competing financial interests or personal relationships that could have appeared to influence the work reported in this paper.


\section*{Acknowledgements}
P.B. and L.D.C. acknowledge the support from UBACyT, 20020220100181BA.
J.G.-G. acknowledges financial support from the Departamento de Industria e Innovación del Gobierno de Aragón y Fondo Social Europeo (FENOL group grant E36-23R) and from Ministerio de Ciencia, Innovación y Universidades (grant PID2023-147734NB-I00).

\appendix

\section{Open power-law SIR: equilibrium and Jacobian}
\label{app:open}

This appendix collects the open power-law SIR model with demographic turnover, a second example of the class of models covered by the trace identity of Sec.~\ref{sec:open}.

Let births occur at rate $dN$ and let the natural death rate be $d$, so that the total population $N$ is constant and the model reads
\begin{align}
\dot S &= dN-\beta S^{p}I^{q}-dS, \label{eq:openS}\\
\dot I &= \beta S^{p}I^{q}-(\mu+d)I, \label{eq:openI}\\
\dot R &= \mu I-dR, \label{eq:openR}
\end{align}
with $S+I+R=N$ at all times, so that the dynamics lives in the $(S,I)$ plane. At an endemic equilibrium
\begin{align}
dN-\beta (S^{*})^{p}(I^{*})^{q}-dS^{*}&=0,\label{eq:openeq1}\\
\beta (S^{*})^{p}(I^{*})^{q}-(\mu+d)I^{*}&=0,\label{eq:openeq2}
\end{align}
and adding both relations gives $S^{*}=N-(\mu+d)I^{*}/d$, with $R^{*}=\mu I^{*}/d$. The Jacobian is
\begin{equation}
J=\begin{pmatrix}
-p\beta S^{p-1}I^{q}-d & -q\beta S^{p}I^{q-1}\\
p\beta S^{p-1}I^{q} & q\beta S^{p}I^{q-1}-(\mu+d)
\end{pmatrix}_{(S^{*},I^{*})}.
\label{eq:openJ}
\end{equation}
Using Eq.~\eqref{eq:openeq2} to eliminate $\beta$, and defining
\begin{equation}
r\equiv\frac{I^{*}}{S^{*}},\qquad m\equiv\frac{d}{\mu+d}\in(0,1),
\label{eq:rm}
\end{equation}
the four entries become $J_{11}=-(\mu+d)(pr+m)$, $J_{12}=-q(\mu+d)$, $J_{21}=p(\mu+d)r$ and $J_{22}=(q-1)(\mu+d)$, so that
\begin{align}
\tr J&=(\mu+d)\big[(q-1)-m-p\,r\big], \label{eq:opentr}\\
\det J&=(\mu+d)^{2}\big[p\,r-m(q-1)\big]. \label{eq:opendet}
\end{align}
For the classical bilinear model, $p=q=1$, the trace is $-(\mu+d)(m+r)<0$ and the endemic state is always stable, which is the well-known statement that oscillations in the classical open SIR are damped. For $q<1$ the trace is again negative. A sign change requires $q>1$, and then $\tr J=0$ at
\begin{equation}
p\,r_H=q-1-m,
\label{eq:openHopf}
\end{equation}
where the determinant takes the value $(\mu+d)^{2}[(q-1)(1-m)-m]$. Imposing that it is positive gives
\begin{equation}
q>\frac{1}{1-m}=1+\frac{d}{\mu}.
\label{eq:openqcond}
\end{equation}
Every ratio $r>0$ is realized by an admissible endemic state, since $S^{*}=N/(1+r/m)$ and $I^{*}=rS^{*}$, and $\beta=(\mu+d)(I^{*})^{1-q}(S^{*})^{-p}$ closes the equilibrium conditions. The Hopf condition~\eqref{eq:openHopf} can therefore always be met by a choice of $\beta$, and the locus is non-empty precisely when Eq.~\eqref{eq:openqcond} holds. Since demographic rates are small compared with recovery rates in acute infections, a weakly superlinear exponent suffices.

A sign change of the trace with a positive determinant gives a pair of purely imaginary eigenvalues; it does not by itself prove the existence of a stable limit cycle, which requires a negative first Lyapunov coefficient. Equation~\eqref{eq:openqcond} is therefore a necessary condition for a Hopf bifurcation, and not a proof that sustained oscillations exist.

\section{Closed SIS model: stability of the nonzero roots and phase diagram}
\label{app:sis}

For a nonzero equilibrium define $g(i)=(1-i)(r_p+r_hi)-1$, so that $\dd i/\dd\tau=i\,g(i)$ and $g(i_\pm)=0$. Since $g'(i)=-2r_hi+(r_h-r_p)$,
\begin{equation}
\frac{\dd}{\dd i}\Big(\frac{\dd i}{\dd\tau}\Big)\Big|_{i=i_\pm}=i_\pm\, g'(i_\pm)=\mp\, i_\pm\sqrt{\Delta},
\label{eq:rootstab}
\end{equation}
and whenever both roots lie in the physical interval the lower one is unstable and the upper one stable.

\begin{figure}[htbp]
\centering
\begin{tikzpicture}
\begin{axis}[
    width=0.80\textwidth,
    height=0.48\textwidth,
    xmin=0,xmax=1.45,
    ymin=0,ymax=4.6,
    xlabel={$r_p=\beta_p/\mu$},
    ylabel={$r_h=\beta_h/\mu$},
    axis lines=left,
    samples=250,
    domain=0:1,
    legend style={draw=none,at={(0.98,0.98)},anchor=north east,font=\small},
    clip=false
]
\addplot[black,dash dot,thick] {(1+sqrt(1-x))^2};
\addlegendentry{$r_h^{+}$: physical saddle-node}
\addplot[black,dotted,thick] {(1-sqrt(1-x))^2};
\addlegendentry{$r_h^{-}$: negative-root collision}
\addplot[black,dashed,thick] coordinates {(1,0) (1,4.6)};
\addlegendentry{$r_p=1$}
\node[align=center,font=\small] at (axis cs:0.32,0.43) {both nonzero roots negative\\only $i=0$ physical};
\node[align=center,font=\small] at (axis cs:0.45,1.55) {$\Delta<0$\\only $i=0$};
\node[align=center,font=\small] at (axis cs:0.42,3.75) {bistability\\$0$ and $i_+$ stable};
\node[align=center,font=\small] at (axis cs:1.22,2.35) {$i=0$ unstable\\$i_+$ stable};
\end{axis}
\end{tikzpicture}
\caption{Phase structure of the SIS mean field, Eq.~\eqref{eq:SISnorm2}. For $r_p<1$, increasing
higher-order transmission crosses a region with two negative nonzero roots, a region with no real
nonzero roots, and finally the physical saddle-node into bistability.}
\label{fig:phase-regions}
\end{figure}
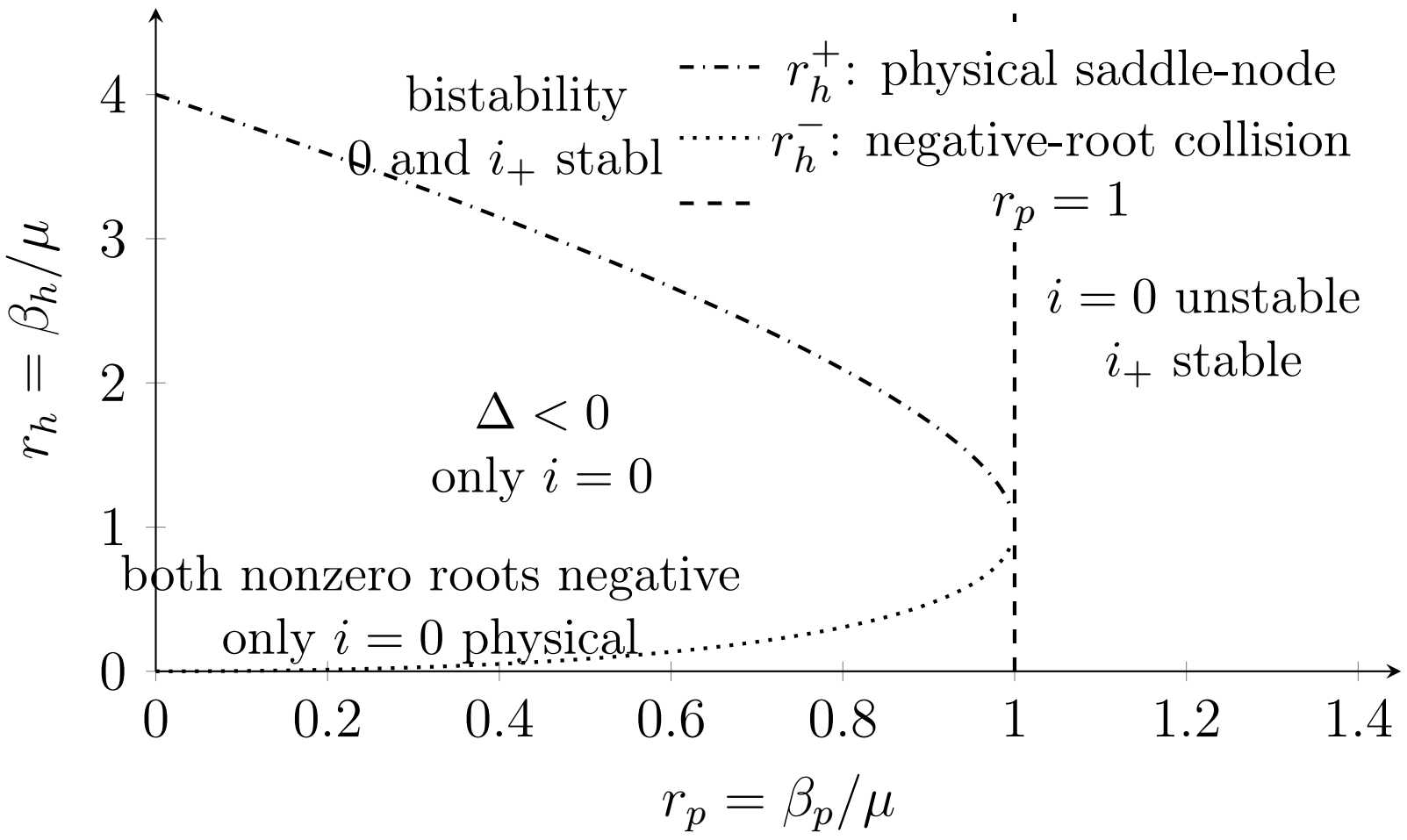

Setting $\Delta=0$ gives $r_h^{2}+2r_h(r_p-2)+r_p^{2}=0$, with roots $r_h^{\pm}=(1\pm\sqrt{1-r_p})^{2}$, real only for $r_p\le1$. The product of the roots of Eq.~\eqref{eq:SISnorm2} is $(1-r_p)/r_h$ and their sum $(r_h-r_p)/r_h$. For $r_p<1$ these divide the half-plane into three regions (Fig.~\ref{fig:phase-regions}): for $r_h<r_h^{-}$ both nonzero roots are negative, since $r_h^{-}<r_p$; for $r_h^{-}<r_h<r_h^{+}$ they are complex; for $r_h>r_h^{+}\ge1>r_p$ both are positive, and $i=0$ and $i_+$ are stable. Only the upper branch, Eq.~\eqref{eq:rhSN}, is a physical saddle-node, in dimensional form $(\beta_p+\beta_h)^{2}=4\mu\beta_h$. At $r_p=1$ the endemic branch is born from $i=0$ in a supercritical transcritical bifurcation for $r_h<1$ and in a backward one for $r_h>1$, which is the mechanism of the bistability.

\section{Higher-order SIRS: Jacobian, admissible interval and extrema of the Hopf locus}
\label{app:sirs}

\subsection{Jacobian and its simplification at the endemic equilibrium}

The Jacobian of Eqs.~\eqref{eq:SIRSs} and~\eqref{eq:SIRSi} is
\begin{equation}
J=\begin{pmatrix}
-r_pi-r_hi^{2}-\rho & -r_ps-2r_hsi-\rho\\[2pt]
r_pi+r_hi^{2} & r_ps+2r_hsi-1
\end{pmatrix}.
\label{eq:SIRSJ}
\end{equation}
At an endemic equilibrium one has $r_ps+r_hsi=1$ and $r_pi+r_hi^{2}=i/s$, so that the four entries collapse to $J_{11}=-i/s-\rho$, $J_{12}=-(1+\rho+r_hsi)$, $J_{21}=i/s$ and $J_{22}=r_hsi$. The trace and determinant are those of Eqs.~\eqref{eq:SIRStr} and~\eqref{eq:SIRSdet}.

\subsection{Saddle-node curve}

The condition $\Delta_\rho=0$, with $\Delta_\rho=(r_h-cr_p)^{2}+4cr_h(r_p-1)$ and $c=1+1/\rho$, is the quadratic $r_h^{2}-2c(2-r_p)\,r_h+c^{2}r_p^{2}=0$ in $r_h$, with roots $r_h=c\,(1\pm\sqrt{1-r_p})^{2}$. As in the SIS case, the root with the plus sign is the physical saddle-node, Eq.~\eqref{eq:SIRSSN}, and the other corresponds to the collision of two negative roots. At $s=s_{\rm BT}$ the Hopf locus meets this curve.

\subsection{Admissible interval of the Hopf locus}

The two admissibility conditions can be solved explicitly. The requirement $r_p\ge0$ in Eq.~\eqref{eq:rpH} gives $s\ge s_0=\rho/(1+\rho-\rho^{2})$. The requirement $\det J>0$ in Eq.~\eqref{eq:detH}, with $i=\rho(1-s)/(1+\rho)$, gives $1-s>\rho(1+\rho)s$, that is
\begin{equation}
s<s_{\rm BT}=\frac{1}{1+\rho+\rho^{2}} .
\label{eq:sBT}
\end{equation}
At $s=s_{\rm BT}$ both the trace and the determinant vanish, a Bogdanov--Takens point, and the linear period $2\pi/\omega_H$ diverges there. The Hopf locus exists, as an interval $s_0\le s<s_{\rm BT}$, if and only if $s_0<s_{\rm BT}$.

\subsection{Proof of the bound on the immunity-loss rate}

Result~\ref{res:golden} states that the locus is non-empty if and only if $\rho^{2}+\rho-1<0$.

\Proof The inequality $s_0<s_{\rm BT}$ reads $\rho(1+\rho+\rho^{2})<1+\rho-\rho^{2}$, that is $\rho^{3}+2\rho^{2}-1<0$. The left-hand side factorizes as $(\rho+1)(\rho^{2}+\rho-1)$, and since $\rho+1>0$ the condition is $\rho^{2}+\rho-1<0$. \eop

\subsection{Maximum of $r_p$ along the locus and the threshold $\rho^{\star}$}

The same parametrization gives the maximum of $r_p$ along the locus. Setting to zero the derivative of Eq.~\eqref{eq:rpH}, one finds that the maximum is attained at $s^{*}=2s_0$ and equals
\begin{equation}
r_p^{\max}(\rho)=\frac{(1+\rho-\rho^{2})^{2}}{4\rho(1+\rho)},
\label{eq:rpmax}
\end{equation}
which behaves as $1/(4\rho)$ for small $\rho$. At $\rho=0.12$ this gives $r_p^{\max}=2.274$, and the locus spans $r_p\in[0,2.27]$ and $r_h\in[7.3,96.5]$, with a linear period that has a minimum of $6.8\,\mu^{-1}$ and diverges at the Bogdanov--Takens end. The oscillatory region reaches values $r_p>1$, where it does not have to compete with a stable disease-free state, if and only if $r_p^{\max}>1$ with the maximum inside the admissible interval. Equating Eq.~\eqref{eq:rpmax} to one gives $\rho^{4}-2\rho^{3}-5\rho^{2}-2\rho+1=0$, a palindromic polynomial whose relevant root is
\begin{equation}
\rho^{\star}=\frac12\Big[1+2\sqrt2-\sqrt{5+4\sqrt2}\,\Big]\simeq0.282 .
\label{eq:rhostar}
\end{equation}
For $\rho>\rho^{\star}$ the closed oscillatory region lies entirely at $r_p<1$.

As a consistency check, the maximum lies at an interior point of the admissible interval, $s^{*}=2s_0<s_{\rm BT}$, as long as $1-\rho-3\rho^{2}-2\rho^{3}>0$, that is, for $\rho\lesssim0.40$. This includes $\rho^{\star}$ and the value $\rho=0.12$ used throughout the text.

\section{Effective exponents: configuration-model construction, ordered limit and estimation protocol}
\label{app:exponents}

\subsection{Stub picture and the group prevalence}

The group prevalence of Eq.~\eqref{eq:Theta} is defined on the configuration-model picture of the hypergraph: the hyperdegree sequence is fixed first, and each node $v$ is given $h_v$ stubs, loose half-connections, one per group the node is going to join. Equivalently, write the name of each node on a list as many times as the number of groups it will join, shuffle the list and cut it in blocks of three; each block is a hyperedge. Two consequences are used below. First, since every triad consumes three stubs, the total number of stubs is $\sum_vh_v=3M_3$. Second, and this is the essential point, drawing a stub at random is not the same as drawing a node at random: a node belonging to a hundred groups appears a hundred times in the list and is hit a hundred times more often than a node belonging to one. A hyperedge is a random draw of three stubs, not of three nodes.

A minimal example makes the gap between node prevalence and group prevalence concrete. Take eleven nodes, one belonging to ten groups and the other ten to one group each, so that there are twenty stubs. If the single infectious node is the sociable one, then $i=1/11\simeq0.09$ while $\Theta=10/20=0.5$: half of all group slots are occupied by an infectious node, with a single infectious individual in the population.

\subsection{The ordered limit}

The derivation of the ordered-limit exponent, summarized in Sec.~\ref{sec:exponents}, is the following.

In the ordered limit the infectious set is the set of all nodes with $h\ge h_c(i)$, the cutoff being fixed by the prevalence constraint
\begin{equation}
\int_{h_c}^{\infty}P(h)\,\dd h=i.
\label{eq:cutoff}
\end{equation}
For $P(h)\sim h^{-\gamma}$ the integral scales as $h_c^{1-\gamma}$, hence
\begin{equation}
h_c(i)\propto i^{-1/(\gamma-1)}:
\label{eq:hc}
\end{equation}
lowering the prevalence raises the cutoff, and the surviving infectious nodes are ever rarer and ever better connected. Substituting in Eq.~\eqref{eq:Theta}, which in the continuum reads $\Theta=\langle h\rangle^{-1}\int_{h_c}^{\infty}hP(h)\,\dd h$, and using $\gamma>2$ so that the integral converges at its upper end,
\begin{equation}
\Theta(i)=\frac1{\langle h\rangle}\int_{h_c}^{\infty}hP(h)\,\dd h\;\propto\;h_c^{\,2-\gamma}\;\propto\;i^{\frac{\gamma-2}{\gamma-1}} .
\label{eq:Thetaord}
\end{equation}

\subsection{Estimation protocol}

Two measurement protocols answer different questions. The transient protocol starts from a random seed, which is annealed by construction ($\Theta=i$), and simply exhibits the mechanism: $\Theta/i$ climbs away from one as the epidemic concentrates on hubs, with nobody having chosen $\omega$. It cannot be used to read an exponent because along a transient $i$ and $t$ are coupled, and the measured slope mixes the incidence relation with the ongoing build-up of correlations, giving spurious values, typically above two. The exponent is therefore read on a quasi-stationary family: $r_p$ is swept, each value is run to stationarity, and the pairs $(i,\Theta)$ and $(i,M_{SII})$ are recorded inside the stationary window only. Each parameter value contributes one point, and the family as a whole sweeps a range of prevalences, which is the incidence relation relevant to the slow dynamics and the one that a mean-field closure should use.

Two precautions are required. First, at large $r_h$ the system is bistable and only possesses high-prevalence stationary states, so there is no low-prevalence window to sample; the measurement is therefore done at $r_h=0$, where the prevalence is set by the pairwise channel and $\Theta$ is read as a purely structural observable on the infectious set. Since the higher-order channel does not feed back, this is a lower bound on the effect, which was verified by repeating the measurement at $r_h=0.2$, where the exponents agree within error. Second, on a heavy-tailed pairwise layer the threshold is not at $r_p=1$. The heterogeneous mean-field threshold is $r_p^{\rm het}=\langle k\rangle^{2}/\langle k^{2}\rangle$, which for our layer is $\simeq0.07$, a discrepancy of more than an order of magnitude before any hyperedge has entered the problem. Sweeping $r_p$ upwards from unity would start the system far above threshold and leave no lever arm in $\log i$; the sweep was done logarithmically from $r_p=0.02$, letting each topology find its own threshold, which yields between 1.0 and 1.4 decades of prevalence in all four cases.

\subsection{Why the two exponents cannot be fitted together}

A technical caveat deserves mention. Fitting $\log A=\log c+q_{\rm eff}\log i+p_{\rm eff}\log(1-i)$ in a single pass does not work. In the window where the power law lives, $i\lesssim0.1$, the two regressors are nearly collinear: $\log(1-i)\simeq-i$ varies over a minute range while $\log i$ runs over decades. The joint fit is ill-conditioned, with a condition number of about 850 on our data, and it sends all the curvature into $p_{\rm eff}$, producing values such as $p_{\rm eff}\approx6.8$ that describe nothing. The exponents must be estimated in two separate windows, $q_{\rm eff}$ from $\log A$ against $\log i$ at $i\ll1$, and $p_{\rm eff}$ from $\log[A/i^{q_{\rm eff}}]$ against $\log(1-i)$ as $i\to1$. Done this way the same data give $q_{\rm eff}=0.924$ and $p_{\rm eff}=1.020$, against a prediction of $0.889$ for $q_{\rm eff}$ at $\gamma=2.8$.

\section{Simulation methods}
\label{app:methods}

\subsection{Substrates}

All simulations use two interaction layers on the same $N$ nodes. The pairwise layer is an Erd\H{o}s--R\'enyi graph with $M_2=N\langle k\rangle/2$ edges. The higher-order layer is a random 3-uniform hypergraph with $M_3=N\langle h\rangle/3$ triads, generated independently of the pairwise layer in the baseline. For the measurement of effective exponents the hypergraph is a configuration model: a hyperdegree sequence with $P(h)\sim h^{-\gamma}$ is drawn, each node receives as many stubs as its hyperdegree, the stubs are shuffled and cut in blocks of three. The additional ensembles of Sec.~\ref{sec:exponents} (hyperedges concentrated on hubs with strength $\zeta$, aligned with triangles of the pairwise projection, inside communities, and a heavy-tailed pairwise layer with a homogeneous hypergraph) are built with identical $N$, $M_2$ and $M_3$, so that $\langle k\rangle$ and $\langle h\rangle$, and therefore the mean-field rates, coincide.

\subsection{Exact stochastic dynamics}

The dynamics is simulated with the exact Gillespie algorithm. In the SIS model the total rates are $R_p=\lambda_pM_{SI}$, $R_h=\lambda_hM_{SII}$ and $\mu N_I$; the SIRS model adds the transitions $I\to R$ and $R\to S$. In the runs of Secs.~\ref{sec:sis} and~\ref{sec:sirs} the transmission events are sampled by thinning: each infectious node proposes one of its edges at rate $\lambda_pk_{\max}$ and one of its triads at rate $\lambda_hh_{\max}$, and the proposal is accepted if the element is active (an $SII$ triad, proposed by either of its two infectious nodes, is accepted with probability $1/2$), which is exact. The numbers $M_{SI}$ and $M_{SII}$ are counted on the whole substrate every $\Delta\tau=1$.

The SIS comparisons of Sec.~\ref{sec:sis} use $N=10^{4}$, twenty realizations for the stationary states and two hundred per seed for the extinction probabilities. The finite-size study of the SIRS model uses $N\in\{1,2.5,5,10,20,40,80,160\}\times10^{3}$ with eight realizations per size, started from $i_0=0.05$ and measured in the window $300<\tau\le1500$ on a grid of step $\Delta\tau=0.1$; the closure factors are recorded in the same runs. The sweep in $\rho$ of \ref{app:numerics} uses the same protocol at $N=10^{4}$. Every realization has a new substrate and a new dynamical seed. The measurements of effective exponents are at $N=2\times10^{4}$, the six ensembles at fixed density at $N=4000$, and the critical seed of purely higher-order transmission at $N=10^{4}$.

\subsection{Observables and protocols}

The closure factors of Eq.~\eqref{eq:closure} are recorded along the run. The critical seed is defined as the crossing of the extinction probability through one half. The discrimination between a limit cycle and a noise-induced quasi-cycle uses the amplitude of the oscillation as a function of $N$ and the height of the spectral peak, and not an autocorrelation index (Numerical observation~\ref{res:observ}). Errors are standard deviations over realizations unless stated otherwise, extinction probabilities are given with $95\%$ Wilson intervals. The exponents $\alpha$ are least-squares fits of $\ln\mathrm{std}(i)$ against $\ln N$ over all non-extinct runs. The spectral peak is the maximum of the Welch periodogram of $i$ (segments of $8192$ points). The period is the mean interval between upward crossings of the mean plus half a standard deviation, each preceded by a downward crossing of the mean minus half a standard deviation. The closure factors are time averages of the instantaneous ratios in Eq.~\eqref{eq:closure} over the stationary window.

\subsection{Local bifurcation analysis}

The Hopf loci are computed from the closed-form parametrizations of Sec.~\ref{sec:sirs}, and verified against the Jacobian evaluated numerically (the trace vanishes to the machine precision and the determinant is positive along the locus). The first Lyapunov coefficient $\ell_1$ is computed with Kuznetsov's formula \cite{Kuz04}, using the exact second and third derivatives of the polynomial vector field. Whether a point lies on the stable or on the unstable side of the locus is determined point by point by evaluating the trace at the displaced equilibrium, and not by perturbing the parameter always in the same direction.

\section{Extended numerical results}
\label{app:numerics}

\subsection{Extinction probabilities in the bistable SIS model}

At $(r_p,r_h)=(0.4,12)$, $N=10^{4}$, $\langle k\rangle=10$, $\langle h\rangle=20$, the extinction probabilities, with $95\%$ Wilson intervals and two hundred realizations per seed (four hundred at $i_0=0.050$), are: $1$ $[0.981,1]$ for $i_0=0.001$, $0.01$ and $0.03$; $0.990$ $[0.975,0.996]$ at $0.050$; $0.970$ $[0.936,0.986]$ at $0.052$; $0.845$ $[0.788,0.889]$ at $0.054$; $0.650$ $[0.582,0.713]$ at $0.056$; $0.495$ $[0.426,0.564]$ at $0.058$; $0.275$ $[0.218,0.341]$ at $0.060$; $0.085$ $[0.054,0.132]$ at $0.062$; $0.010$ $[0.003,0.036]$ at $0.066$; and $0$ $[0,0.019]$ for $i_0=0.07$, $0.10$ and $0.30$. Linear interpolation places the crossing through one half at $i_0=0.0579$, against $i_-=0.0548$ in mean field. The shift is a closure effect. The closure factors measured in the endemic state at the same point, $\phi_p=0.9965$ and $\phi_h=0.955$, inserted into Eq.~\eqref{eq:roots} as $r_p\to\phi_pr_p$ and $r_h\to\phi_hr_h$, give $i_-=0.0579$. The check is heuristic, since the factors are measured on the upper branch and not along the trajectories that decide the basin. The width of the transition, about $0.01$ in $i_0$ between extinction probabilities of $0.97$ and $0.09$, reflects the demographic noise at this $N$.

\subsection{Exponents measured on configuration-model hypergraphs}

The exponents of $\Theta$ and of $A$ were measured separately on configuration-model hypergraphs in the ordered limit, at $N=2\times10^{4}$ and $\langle h\rangle=20$, averaging over hypergraph realizations. The primitive relation is reproduced: for $\gamma=2.3,2.5,2.8,3.0,3.5$ and $4.0$ the measured exponents of $\Theta$ are $0.303\pm0.016$, $0.377\pm0.016$, $0.467\pm0.016$, $0.513\pm0.015$, $0.601\pm0.014$ and $0.659\pm0.011$, against the predictions $0.231$, $0.333$, $0.444$, $0.500$, $0.600$ and $0.667$. The exponents of $A$ come out systematically low, because $\Theta$ is not small in the accessible window, with measured values $0.454\pm0.034$, $0.637\pm0.032$, $0.844\pm0.034$, $0.947\pm0.032$, $1.149\pm0.029$ and $1.258\pm0.030$ against the predictions $0.462$, $0.667$, $0.889$, $1.000$, $1.200$ and $1.333$. The residual gap is attributed to finite size, in the sense that the fitting window does not reach $\Theta\ll1$.

\subsection{Hyperedge ensembles at fixed density}

The complementary experiment addresses directly the question of rearranging hyperedges at fixed density. Six ensembles were built with identical $N$, $M_2$ and $M_3$, and therefore identical $\langle k\rangle=10$ and $\langle h\rangle=20$, at $N=4000$ and evaluated at $(r_p,r_h)=(0.4,12)$, inside the bistable region. The mean-field parametrization assigns the same effective rates to all of them and predicts $i_c=0.0548$ and $i_+=0.9118$ for the six. The measured critical seeds are $0.0553$ for uniform hyperedges (factor $1.0$), $0.0476$ for hub-concentrated hyperedges with $\zeta=1.5$ (factor $1.2$; $\sigma_h/\langle h\rangle=0.48$, $h_{\max}=67$, $\mathrm{corr}(k,h)=0.884$), $0.0504$ for hyperedges aligned with triangles of the pairwise projection (factor $1.1$), $0.0400$ for hyperedges inside communities (factor $1.4$), $0.0173$ for a configuration model with $\gamma=2.8$ (factor $3.2$; $\sigma_h/\langle h\rangle=1.96$, $h_{\max}=940$), and $0.0085$ for a heavy-tailed pairwise layer (factor $6.5$). The endemic prevalence, on the other hand, is reproduced well by mean field in the six cases ($0.87$--$0.91$ against $0.9118$): it is the basin boundary that is not. Since the critical seed is precisely the quantity that matters for eradication policy, this is the practically relevant failure. The structural amplification of $A(i)$ at $i=0.02$ ranges from $2.2$ in the triangle-aligned ensemble to $85$ in the configuration-model ensemble, which is the structural counterpart of the same effect.

\subsection{Classification of the SIRS Hopf locus}

Which side of the locus is unstable is not the same along the whole surface, so perturbing $r_h$ always in the same direction leaves half of the points on the stable side and suggests, incorrectly, that there is no cycle; the side must be determined point by point from $\tr J$ at the displaced equilibrium. Along the cut $r_p=2$ at $\rho=0.12$ the mean-field cycle amplitude grows as $\sqrt\varepsilon$, with $\varepsilon=|r_h/r_h^{H}-1|$ measured from each Hopf point into the oscillatory region: for $\varepsilon$ between $10^{-3}$ and $0.2$, $\mathrm{amp}/\sqrt\varepsilon$ stays within $7\%$ of $0.281$ on the lower branch ($r_h^{H}=14.10$) and of $0.276$ on the upper one ($r_h^{H}=46.79$), the signature of a supercritical bifurcation. In the subcritical range, at a point with $\rho=0.5$ slightly on the stable side, small kicks relax to the endemic equilibrium, while a kick of $0.04$ crosses an unstable cycle and the system falls to the disease-free state.

On a $110\times110$ grid at $\rho=0.12$ a fraction $19.0\%$ of the pixels have an unstable focus, and $27.3\%$ of those, all at $r_p<1$, collapse to the disease-free state rather than settling on a cycle. Along the cut $r_p=2$ the two Hopf points are at $r_h=14.10$ and $r_h=46.79$; the amplitude grows from zero at the first, is $0.17$ at $r_h=30$ and shrinks back to zero at the second.

\subsection{Finite-size scaling and the valley experiment in the SIRS model}

At the point $(r_p,r_h)=(2,30)$ the mean-field attractor is a cycle with standard deviation $0.0533$, peak-to-peak amplitude $0.171$ and period $11.3$. The simulated standard deviation is $0.0908$, $0.0903$, $0.0894$, $0.0894$ and $0.0894$ for $N=10^{4}$, $2\times10^{4}$, $4\times10^{4}$, $8\times10^{4}$ and $1.6\times10^{5}$, with standard deviations over realizations below $5\times10^{-4}$. The peak-to-peak amplitude decreases slowly over the same range, from $0.50$ to $0.40$, and the valley rises from $i_{\min}=0.0022$ to $0.0073$, because the extreme excursions become rarer as $N$ grows. This is why the standard deviation, and not the peak-to-peak amplitude, is used for the scaling. The period stays at $16.4$ and the spectral peak at $f=0.061$. Extinctions: $8/8$ at $N=10^{3}$ and $2.5\times10^{3}$, $5/8$ at $5\times10^{3}$ and none above.

At $(r_p,r_h)=(3.2,10)$ the mean-field attractor is a point. The product $\mathrm{std}(i)\sqrt N$ stays between $0.90$ and $0.98$ from $N=10^{3}$ to $1.6\times10^{5}$, and the spectral peak sits at $f\simeq0.079$, against $0.090$ for the damped eigenfrequency of the bare mean field. Three of the eight runs went extinct at $N=10^{3}$, none above.

The dependence on $\rho$ was measured at $N=10^{4}$ on a grid with $r_p\in\{1.4,1.8,2.2,2.8\}$ and five values of $r_h$ for each $r_p$, with eight realizations per point. Out of $160$ runs per value of $\rho$, $117$ go extinct at $\rho=0.08$, $43$ at $0.12$, $14$ at $0.16$ and none at $0.20$, $0.25$ and $0.35$. The largest standard deviation of $i$ over the grid, averaged over the surviving runs, is $0.092$, $0.110$, $0.114$, $0.088$, $0.024$ and $0.013$ for these six values. The largest oscillation is thus found at $\rho=0.16$, at $(r_p,r_h)=(1.4,43.1)$, where two of the eight runs go extinct. At every $\rho$ between $0.08$ and $0.20$ the point of maximum measured oscillation is, for the nominal mean field, a stable fixed point, and for the closure-corrected mean field, with the factors measured at that point, an unstable focus. Two such points were followed from $N=10^{4}$ to $1.6\times10^{5}$, with eight realizations per size: $(2.2,47.9)$ at $\rho=0.12$ and $(1.4,18.7)$ at $\rho=0.20$. No run goes extinct, and the standard deviation converges to $0.0886$ and $0.0870$, with $\alpha=0.0055\pm0.0010$ and $0.0041\pm0.0012$. They are limit cycles at points where the bare mean field has none.

\subsection{Immunity duration and the choice of parameters for observing the cycle in the SIRS model}

All the above is at fixed $\rho$. Sweeping it exposes a trade-off, because $\rho$ moves two things in opposite directions. Raising $\rho$ makes the valley of the cycle shallower, which is good for observability, but the oscillatory region shifts towards $r_p<1$ and shrinks, which is bad, as Eqs.~\eqref{eq:rpmax} and~\eqref{eq:rhostar} quantify. The two analytic thresholds are $\rho<0.618$ for the existence of any Hopf point (Result~\ref{res:golden}) and $\rho<\rho^{\star}\simeq0.282$ for the region to reach $r_p>1$. Mean field can then be asked for the largest amplitude attainable subject to a comfortable valley, $Ni_{\min}>10$ at $N=10^{4}$. It nominates points hugging $r_p\simeq1$ with predicted valleys of tens to hundreds of individuals. Simulated at exactly those points, nine in all, one for each of nine values of $\rho$ between $0.04$ and $0.30$, every run goes extinct, at $N=10^{4}$ and at $N=3\times10^{4}$ (eight realizations for each size and for each of the seeds $i_0=0.05$ and $0.10$, $288$ runs), while the reference point $(2,30)$, which the criterion does not select, survives every run at $N\ge10^{4}$.

\Observation{The valley criterion must be evaluated on the corrected mean field}\label{res:valley}
The mean-field valley criterion fails for two distinct reasons, both consequences of the same closure error. At $\rho\lesssim0.08$ the nominated optima are comfortably above threshold but the real valley is much deeper than predicted, fifteen times at the reference point with $N=10^{4}$, which pushes it below one individual at that size. At $\rho\gtrsim0.10$ the nominated optima sit so close to $r_p=1$ that the effective value $\phi_pr_p\simeq0.86\,r_p$ falls below unity: there is no epidemic at all, let alone a fragile cycle.


\begin{thebibliography}{99}

\bibitem{KM27} W.~O. Kermack and A.~G. McKendrick, A contribution to the mathematical theory of epidemics, Proc.\ R.\ Soc.\ Lond.\ A \textbf{115}, 700 (1927).

\bibitem{PL68} I.~Prigogine and R.~Lefever, Symmetry breaking instabilities in dissipative systems. II, J.\ Chem.\ Phys.\ \textbf{48}, 1695 (1968).

\bibitem{Pri80} I.~Prigogine, \emph{From Being to Becoming: Time and Complexity in the Physical Sciences} (W.~H. Freeman, San Francisco, 1980).

\bibitem{Pri97} I.~Prigogine, \emph{The End of Certainty: Time, Chaos, and the New Laws of Nature} (Free Press, New York, 1997).

\bibitem{AM87} R.~M. Anderson and R.~M. May, \emph{Infectious Diseases of Humans: Dynamics and Control} (Oxford University Press, Oxford, 1987).

\bibitem{Bai75} N.~T.~J. Bailey, \emph{The Mathematical Theory of Infectious Diseases and its Applications} (Griffin, London, 1975).

\bibitem{WW45} E.~B. Wilson and J.~Worcester, The law of mass action in epidemiology. II, Proc.\ Natl.\ Acad.\ Sci.\ USA \textbf{31}, 109 (1945).

\bibitem{LLI86} W.-m. Liu, S.~A. Levin, and Y.~Iwasa, Influence of nonlinear incidence rates upon the behavior of SIRS epidemiological models, J.\ Math.\ Biol.\ \textbf{23}, 187 (1986).

\bibitem{LHL87} W.-m. Liu, H.~W. Hethcote, and S.~A. Levin, Dynamical behavior of epidemiological models with nonlinear incidence rates, J.\ Math.\ Biol.\ \textbf{25}, 359 (1987).

\bibitem{HvdD91} H.~W. Hethcote and P.~van den Driessche, Some epidemiological models with nonlinear incidence, J.\ Math.\ Biol.\ \textbf{29}, 271 (1991).

\bibitem{Hoc91} M.~E. Hochberg, Non-linear transmission rates and the dynamics of infectious disease, J.\ Theor.\ Biol.\ \textbf{153}, 301 (1991).

\bibitem{Het94} H.~W. Hethcote, A thousand and one epidemic models, in \emph{Frontiers in Mathematical Biology}, edited by S.~A. Levin (Springer-Verlag, Berlin, 1994), pp.\ 504--515.

\bibitem{Wan14} T.~Wang, Pattern dynamics of an epidemic model with nonlinear incidence rate, Nonlinear Dyn.\ \textbf{77}, 31 (2014).

\bibitem{Jia23} Z.~Jiang, Z.~Yuan, and L.~Huang, Dynamics analysis on a chronic epidemic model with diffusion, Discrete Contin.\ Dyn.\ Syst.\ B \textbf{28}, 3107 (2023).

\bibitem{KMa20} K.~Kosmidis and P.~Macheras, A fractal kinetics SI model can explain the dynamics of COVID-19 epidemics, PLoS ONE \textbf{15}, e0237304 (2020).

\bibitem{MG21} E.~Y. Mun and F.~Geng, An epidemic model for non-first-order transmission kinetics, PLoS ONE \textbf{16}, e0247512 (2021).

\bibitem{Kom20} N.~L. Komarova, L.~M. Schang, and D.~Wodarz, Patterns of the COVID-19 pandemic spread around the world: exponential versus power laws, J.\ R.\ Soc.\ Interface \textbf{17}, 20200518 (2020).

\bibitem{Vib16} C.~Viboud, L.~Simonsen, and G.~Chowell, A generalized-growth model to characterize the early ascending phase of infectious disease outbreaks, Epidemics \textbf{15}, 27 (2016).

\bibitem{Ros20} C.~Rose, A.~J. Medford, C.~F. Goldsmith, T.~Vegge, J.~S. Weitz, and A.~A. Peterson, Heterogeneity in susceptibility dictates the order of epidemic models, J.\ Theor.\ Biol.\ (2021); arXiv:2005.04704.

\bibitem{Ia19} I.~Iacopini, G.~Petri, A.~Barrat, and V.~Latora, Simplicial models of social contagion, Nat.\ Commun.\ \textbf{10}, 2485 (2019), doi:10.1038/s41467-019-10431-6.

\bibitem{Ale04} M.~E. Alexander and S.~M. Moghadas, Periodicity in an epidemic model with a generalized non-linear incidence, Math.\ Biosci.\ \textbf{189}, 75 (2004), doi:10.1016/j.mbs.2004.01.003.

\bibitem{Len22} H.~Leng, Y.~Zhao, J.~Luo, and Y.~Ye, Simplicial epidemic model with birth and death, Chaos \textbf{32}, 093144 (2022), doi:10.1063/5.0092489.

\bibitem{Wan21} D.~Wang, Y.~Zhao, J.~Luo, and H.~Leng, Simplicial SIRS epidemic models with nonlinear incidence rates, Chaos \textbf{31}, 053112 (2021), doi:10.1063/5.0040518.

\bibitem{Lan20} N.~W. Landry and J.~G. Restrepo, The effect of heterogeneity on hypergraph contagion models, Chaos \textbf{30}, 103117 (2020), doi:10.1063/5.0020034.

\bibitem{Arr20} G.~Ferraz de Arruda, G.~Petri, and Y.~Moreno, Social contagion models on hypergraphs, Phys.\ Rev.\ Research \textbf{2}, 023032 (2020), doi:10.1103/PhysRevResearch.2.023032.

\bibitem{Mat20} J.~T. Matamalas, S.~G\'omez, and A.~Arenas, Abrupt phase transition of epidemic spreading in simplicial complexes, Phys.\ Rev.\ Research \textbf{2}, 012049 (2020), doi:10.1103/PhysRevResearch.2.012049.

\bibitem{StO21} G.~St-Onge, H.~Sun, A.~Allard, L.~H\'ebert-Dufresne, and G.~Bianconi, Universal nonlinear infection kernel from heterogeneous exposure on higher-order networks, Phys.\ Rev.\ Lett.\ \textbf{127}, 158301 (2021), doi:10.1103/PhysRevLett.127.158301.

\bibitem{Arr23} G.~Ferraz de Arruda, G.~Petri, P.~M. Rodriguez, and Y.~Moreno, Multistability, intermittency, and hybrid transitions in social contagion models on hypergraphs, Nat.\ Commun.\ \textbf{14}, 1375 (2023), doi:10.1038/s41467-023-37118-3.

\bibitem{KG24} J.-H. Kim and K.-I. Goh, Higher-order components dictate higher-order contagion dynamics in hypergraphs, Phys.\ Rev.\ Lett.\ \textbf{132}, 087401 (2024), doi:10.1103/PhysRevLett.132.087401.

\bibitem{Mal25} F.~Malizia, S.~Lamata-Ot\'in, M.~Frasca, V.~Latora, and J.~G\'omez-Garde\~nes, Hyperedge overlap drives explosive transitions in systems with higher-order interactions, Nat.\ Commun.\ \textbf{16}, 555 (2025), doi:10.1038/s41467-024-55506-1.

\bibitem{Man26} M.~Mancastroppa, M.~Karsai, and A.~Barrat, Adaptive behaviors neutralize bistable explosive transitions in higher-order contagion, arXiv:2601.05801 (2026).

\bibitem{Bat20} F.~Battiston, G.~Cencetti, I.~Iacopini, V.~Latora, M.~Lucas, A.~Patania, J.-G. Young, and G.~Petri, Networks beyond pairwise interactions: Structure and dynamics, Phys.\ Rep.\ \textbf{874}, 1 (2020), doi:10.1016/j.physrep.2020.05.004.

\bibitem{Bat21} F.~Battiston \emph{et al.}, The physics of higher-order interactions in complex systems, Nat.\ Phys.\ \textbf{17}, 1093 (2021), doi:10.1038/s41567-021-01371-4.

\bibitem{Bic23} C.~Bick, E.~Gross, H.~A. Harrington, and M.~T. Schaub, What are higher-order networks?, SIAM Rev.\ \textbf{65}, 686 (2023), doi:10.1137/21M1414024.

\bibitem{Arr24} G.~Ferraz de Arruda, A.~Aleta, and Y.~Moreno, Contagion dynamics on higher-order networks, Nat.\ Rev.\ Phys.\ \textbf{6}, 468 (2024), doi:10.1038/s42254-024-00733-0.

\bibitem{PCVV15} R.~Pastor-Satorras, C.~Castellano, P.~Van Mieghem, and A.~Vespignani, Epidemic processes in complex networks, Rev.\ Mod.\ Phys.\ \textbf{87}, 925 (2015), doi:10.1103/RevModPhys.87.925.

\bibitem{McK05} A.~J. McKane and T.~J. Newman, Predator-prey cycles from resonant amplification of demographic stochasticity, Phys.\ Rev.\ Lett.\ \textbf{94}, 218102 (2005), doi:10.1103/PhysRevLett.94.218102.

\bibitem{Alo07} D.~Alonso, A.~J. McKane, and M.~Pascual, Stochastic amplification in epidemics, J.\ R.\ Soc.\ Interface \textbf{4}, 575 (2007), doi:10.1098/rsif.2006.0192.

\bibitem{Gho10} S.~Ghose and R.~Adhikari, Endogenous quasicycles and stochastic coherence in a closed endemic model, Phys.\ Rev.\ E \textbf{82}, 021913 (2010), doi:10.1103/PhysRevE.82.021913.

\bibitem{Bur21} G.~Burgio, A.~Arenas, S.~G\'omez, and J.~T. Matamalas, Network clique cover approximation to analyze complex contagions through group interactions, Commun.\ Phys.\ \textbf{4}, 111 (2021), doi:10.1038/s42005-021-00618-z.

\bibitem{Bur24} G.~Burgio, S.~G\'omez, and A.~Arenas, Triadic approximation reveals the role of interaction overlap on the spread of complex contagions on higher-order networks, Phys.\ Rev.\ Lett.\ \textbf{132}, 077401 (2024), doi:10.1103/PhysRevLett.132.077401.

\bibitem{Gle13} J.~P. Gleeson, Binary-state dynamics on complex networks: Pair approximation and beyond, Phys.\ Rev.\ X \textbf{3}, 021004 (2013), doi:10.1103/PhysRevX.3.021004.

\bibitem{Kuz04} Yu.~A. Kuznetsov, \emph{Elements of Applied Bifurcation Theory}, 3rd ed. (Springer, New York, 2004).
\end{thebibliography}
\end{document}